\documentclass[reprint,onecolumn,notitlepage,aps,prd,11pt,superscriptaddress,showkeys]{revtex4-2}

\usepackage[T1]{fontenc}
\usepackage{lmodern}
\usepackage{microtype}
\usepackage{amsmath,amssymb}
\usepackage{graphicx}
\usepackage{booktabs}
\usepackage{placeins}
\usepackage{xcolor}
\usepackage[unicode,colorlinks=true,allcolors=blue!52!black]{hyperref}
\usepackage[nameinlink,noabbrev]{cleveref}

\graphicspath{{figures/}}
\newcommand{\forceunit}{meV/\AA}
\newcommand{\energyunit}{meV/atom}
\hypersetup{
  pdftitle={Wisevolve Potential Trainer: Sub-Hour Training of NEP and qNEP Models on a Single GPU},
  pdfsubject={Single-GPU training of neuroevolution potentials},
  pdfauthor={Hekai Bu and Zheyong Fan}
}

\begin{document}
\title{Wisevolve Potential Trainer: Sub-Hour Training of NEP and qNEP Models on a Single GPU}
\author{Hekai Bu}
\email{hekai\_bu@whu.edu.cn}
\affiliation{Wisevolve, Jinzhou, P. R. China}
\affiliation{College of Physical Science and Technology, Bohai University, Jinzhou 121013, P. R. China}

\author{Zheyong Fan}
\email{brucenju@gmail.com}
\affiliation{Wisevolve, Jinzhou, P. R. China}
\affiliation{College of Physical Science and Technology, Bohai University, Jinzhou 121013, P. R. China}

\begin{abstract}
Training machine-learned interatomic potentials for diverse compositions and structures often requires large reference datasets and substantial computational time.
We present the Wisevolve Potential Trainer (WPT), CUDA-native software for training the neuroevolution potential (NEP) and the neuroevolution potential with dynamic charges (qNEP).
For each mini-batch, WPT evaluates the loss, computes its analytical gradients, and updates the model parameters on the GPU.
On a single RTX 5090, each of the 44 selected NEP fits across 19 datasets takes at most 46.3 min. 
Training each of the three qNEP modes on water data with Born effective charge labels takes less than 30 min.
On the same GPU, WPT completes 100 epochs on the original NEP89 dataset (537,641 configurations) in 37.6 min at a batch size of 512. 
We then expand this dataset to broaden its chemical coverage and train a separate model, NEP89-WPT.
Among the models compared on the Matbench Discovery molecular dynamics benchmark, NEP89-WPT achieves the highest combined molecular dynamics score (0.825) and the shortest reported simulation time (6.8 min).
\end{abstract}

\maketitle
\section{Introduction}
\label{sec:introduction}

Machine-learned interatomic potentials approximate first-principles energies and forces at substantially lower computational cost, enabling molecular dynamics (MD) simulations of larger systems over longer times \cite{Unke2021MLFF}.
Universal potentials such as MACE-MP-0 \cite{Batatia2025MACE}, MatterSim \cite{Yang2024MatterSim}, and NEP89 \cite{Liang2026NEP89} are trained on large, diverse datasets to describe a wide range of compositions and structures.
The Materials Project Trajectory (MPtrj) \cite{Deng2023CHGNet} and Open Materials 2024 (OMat24) \cite{BarrosLuque2026OMat24} datasets, for example, contain approximately 1.6 million and 118 million configurations, respectively. 
Because each epoch requires a full pass through the training set, fitting potentials at this scale can be computationally expensive.

Among these universal potentials, NEP89 \cite{Liang2026NEP89} is based on the neuroevolution potential (NEP) framework \cite{Fan2021NEP}.
NEP expresses the total potential energy as a sum of atomic site energies.
Each site energy is predicted by a feedforward neural network with a single hidden layer from radial and angular descriptors of the local atomic environment.
NEP models have been applied to a wide range of materials research problems, including heat transport in amorphous silica \cite{Liang2023Silica}, mechanical deformation of monolayer fullerene networks \cite{Ying2023Fullerene}, radiation damage in tungsten \cite{Liu2023TungstenRadiation}, structural phase transitions in inorganic halide perovskites \cite{Fransson2023HalidePhase}, and lithium-ion transport in garnet electrolytes \cite{Yan2024LithiumDiffusion}.
To describe charge redistribution and the associated long-range electrostatic interactions, the neuroevolution potential with dynamic charges (qNEP) \cite{Fan2026qNEP} extends NEP by predicting environment-dependent partial charges and using them to evaluate an explicit electrostatic energy term.
The charge model also enables the calculation of Born effective charge (BEC) tensors, which quantify the response of polarization to atomic displacements.

NEP and qNEP can be trained using the separable natural evolution strategy (SNES) \cite{Wierstra2014NES} implemented in the Graphics Processing Units Molecular Dynamics (GPUMD) package \cite{Fan2022GPUMD,Xu2025GPUMD4}.
SNES updates a search distribution based on the loss values of a population of candidate parameter sets.
Evaluating the loss for this population at each iteration can make fitting time-consuming for large reference datasets.
Gradient-based fitting uses the loss gradient at the current parameter values to guide each update.
Analytical gradients have been used to train NEP in the CUDA-based gradient-optimized NEP (GNEP) implementation \cite{Huang2026GNEP} and in TorchNEP \cite{Wu2026TorchNEP}, which uses PyTorch and a two-stage training procedure.
However, both implementations are limited to the standard NEP framework and do not support gradient-based training of qNEP.
Extending gradient-based training to qNEP requires differentiating the electrostatic contributions to energies, forces, and virials with respect to the model parameters, including their dependence on the predicted charges.
Fitting to reference BECs additionally requires parameter derivatives of the predicted polarization response.

We present the Wisevolve Potential Trainer (WPT), a CUDA implementation of gradient-based training for NEP and qNEP.
WPT combines the force and virial contributions to the loss gradient in a single directional derivative and supports BEC fitting in all three qNEP modes.
The GPU performs the forward calculation, analytical differentiation, and parameter updates.
We benchmark single-GPU NEP training across 19 datasets and three GPU models, train qNEP models on water data, and test large-scale training on the original NEP89 dataset.
We train NEP89-WPT on an expanded dataset and evaluate it on Matbench Discovery. 
For the MD benchmark, we run NEP89-WPT and report the combined molecular dynamics score (CMDS).
We compare liquid-water radial distribution functions (RDFs) from classical MD (CMD) and path-integral MD (PIMD) with experiment.

\section{Theory and GPU Implementation}
\label{sec:methodology}

\subsection{The NEP Method}
\label{sec:nep_framework}

In NEP4, the site energy of each atom is expressed as a function of radial and angular descriptors of its local atomic environment \cite{Song2024UNEP16,Xu2025GPUMD4}.
For a configuration \(s\) containing \(N_s\) atoms, the columns of the cell matrix \(\mathbf H_s\) are the cell vectors.
Let \(\mathbf r_{ij}=\mathbf r_j-\mathbf r_i\) denote the displacement from atom \(i\) to the relevant periodic image of its neighbor \(j\).
The distance \(r_{ij}=\|\mathbf r_{ij}\|_2\) and unit direction \(\widehat{\mathbf r}_{ij}=\mathbf r_{ij}/r_{ij}\) enter the descriptor construction.
The radial descriptor components are obtained by summing radial functions over neighbors within the radial cutoff \(r_{\mathrm c}^{\mathrm R}\),
\begin{equation}
 d_n^i=\sum_{j\ne i}g_n^{\mathrm R}(r_{ij}),
 \label{eq:radial_descriptor}
\end{equation}
where \(0\le n\le n_{\max}^{\mathrm R}\).

The radial functions used in both radial and angular descriptors are expressed as linear combinations of basis functions.
Let \(X\in\{\mathrm R,\mathrm A\}\) denote the radial and angular channels, respectively.
For a central atom of species \(I\) and a neighbor of species \(J\),
\begin{equation}
 g_n^X(r_{ij})=
 \sum_{k=0}^{N_{\mathrm{bas}}^X}
 c_{nk}^{IJ,X}f_k^X(r_{ij}),
 \label{eq:radial_function}
\end{equation}
where \(c_{nk}^{IJ,X}\) are trainable expansion coefficients for the ordered species pair \(I,J\) in channel \(X\).
The two channels have independent sets of expansion coefficients, cutoff radii \(r_{\mathrm c}^X\), maximum descriptor orders \(n_{\max}^X\), and basis expansion orders \(N_{\mathrm{bas}}^X\).
The basis expansion contains \(N_{\mathrm{bas}}^X+1\) terms.
The basis functions are constructed from Chebyshev polynomials of the first kind \(T_k\) and a smooth cutoff function \(f_{\mathrm c}^X\) \cite{Ying2025NEPReview,Xu2025GPUMD4},
\begin{equation}
 f_k^X(r_{ij})=
 \frac12\left[
 T_k\!\left(
 2\left(\frac{r_{ij}}{r_{\mathrm c}^X}-1\right)^2-1
 \right)+1
 \right]f_{\mathrm c}^X(r_{ij}),
 \label{eq:basis}
\end{equation}
\begin{equation}
 f_{\mathrm c}^X(r_{ij})=
 \begin{cases}
 \displaystyle\frac12\left[
 1+\cos\!\left(\pi\frac{r_{ij}}{r_{\mathrm c}^X}\right)
 \right], & r_{ij}\le r_{\mathrm c}^X,\\[3pt]
 0, & r_{ij}>r_{\mathrm c}^X.
 \end{cases}
 \label{eq:cutoff}
\end{equation}

The angular descriptors additionally depend on the relative orientations of neighboring atoms.
The three-body descriptor components are defined in terms of Legendre polynomials \(P_\ell\) \cite{Ying2025NEPReview,Xu2025GPUMD4},
\begin{equation}
 \begin{aligned}
 d_{n\ell}^i={}&
 \frac{2\ell+1}{4\pi}
 \sum_{j\ne i}\sum_{k\ne i}
 g_n^{\mathrm A}(r_{ij})\\
 &\times g_n^{\mathrm A}(r_{ik})
 P_\ell(\cos\theta_{ijk}),
 \end{aligned}
 \label{eq:angular_legendre}
\end{equation}
where \(\cos\theta_{ijk}=
\widehat{\mathbf r}_{ij}\cdot\widehat{\mathbf r}_{ik}\),
\(0\le n\le n_{\max}^{\mathrm A}\), and
\(1\le\ell\le\ell_{\max}^{\mathrm{3b}}\).
Both neighbor sums are restricted to the angular cutoff \(r_{\mathrm c}^{\mathrm A}\).
Using the spherical-harmonic addition theorem, these components can be evaluated without explicitly summing over pairs of neighbors.
The spherical-harmonic moments are
\begin{equation}
 A_{n\ell m}^i=
 \sum_{j\ne i}
 g_n^{\mathrm A}(r_{ij})
 Y_{\ell m}(\widehat{\mathbf r}_{ij}),
 \label{eq:angular_moments}
\end{equation}
where \(Y_{\ell m}\) is an orthonormal complex spherical harmonic of degree \(\ell\) and order \(m\).
The rotationally invariant three-body components are equivalently expressed as
\begin{equation}
 d_{n\ell}^i=
 \sum_{m=-\ell}^{\ell}
 (-1)^m A_{n\ell m}^i A_{n\ell,-m}^i.
 \label{eq:radial_angular}
\end{equation}
This formulation reduces the computational complexity of evaluating the three-body components from quadratic to linear in the number of neighbors for fixed descriptor orders.
Higher-body rotational invariants can also be constructed from these spherical-harmonic moments \cite{Ying2025NEPReview,Xu2025GPUMD4}.

The radial and angular descriptors form the descriptor vector \(\mathbf d^i\).
Its scaled components \(x_\nu^i=\sigma_\nu d_\nu^i\) are inputs to a feedforward neural network with a single hidden layer for species \(I\), with the scale factors \(\sigma_\nu\) held fixed during differentiation.
The activation of hidden neuron \(\mu\) is
\begin{equation}
 a_\mu^i=
 \tanh\!\left(
 \sum_{\nu=1}^{N_{\mathrm{des}}}
 w_{\mu\nu}^{(0),I}x_\nu^i-b_\mu^{(0),I}
 \right),
 \label{eq:hidden_activation}
\end{equation}
and the site energy is
\begin{equation}
 U_i=
 \sum_{\mu=1}^{N_{\mathrm{neu}}}
 w_\mu^{(1),I}a_\mu^i-b^{(1)}.
 \label{eq:site_energy}
\end{equation}
Here, \(\mu\) and \(\nu\) index the \(N_{\mathrm{neu}}\) hidden neurons and \(N_{\mathrm{des}}\) descriptor components, respectively.
The input weights \(w_{\mu\nu}^{(0),I}\), output weights \(w_\mu^{(1),I}\), and hidden biases \(b_\mu^{(0),I}\) depend on the species of the central atom.
The output bias \(b^{(1)}\) is shared across species \cite{Song2024UNEP16}.

The local energy of configuration \(s\) is given by the sum of the atomic site energies,
\begin{equation}
 E_{s,0}=\sum_{i=1}^{N_s}U_i.
 \label{eq:local_energy}
\end{equation}
For NEP, the total potential energy is \(E_s=E_{s,0}\).
The force on atom \(i\) and the configurational virial tensor can be expressed in terms of derivatives of the site energies with respect to the relative displacement vectors \cite{Fan2022GPUMD,Xu2025GPUMD4},
\begin{equation}
 \mathbf F_{si}=
 \sum_{j\ne i}
 \left(
 \frac{\partial U_i}{\partial\mathbf r_{ij}}
 -
 \frac{\partial U_j}{\partial\mathbf r_{ji}}
 \right),
 \label{eq:nep_force}
\end{equation}
\begin{equation}
 \mathbf W_s=
 \sum_{i=1}^{N_s}\sum_{j\ne i}
 \mathbf r_{ij}\otimes
 \frac{\partial U_j}{\partial\mathbf r_{ji}},
 \label{eq:nep_virial}
\end{equation}
where \(\otimes\) denotes the outer product.

For the subsequent derivation of analytical gradients, it is convenient to express the forces and virials for both NEP and qNEP as derivatives of the total potential energy.
The force on atom \(i\) is the negative gradient of \(E_s\) with respect to its position at fixed cell,
\begin{equation}
 \mathbf F_{si}=-\nabla_{\mathbf r_i}E_s.
 \label{eq:force_prediction}
\end{equation}
The configurational virial follows from a homogeneous deformation of the atomic positions and cell vectors.
Both are transformed by left multiplication with \(I_3+\boldsymbol\eta^{\mathsf T}\), where \(I_3\) is the \(3\times3\) identity matrix and \(\boldsymbol\eta\) is a dimensionless deformation tensor.
For Cartesian indices \(\alpha\) and \(\beta\), the virial component is
\begin{equation}
 W_{s,\alpha\beta}=
 -\left.
 \frac{\partial E_s}{\partial\eta_{\alpha\beta}}
 \right|_{\boldsymbol\eta=0}.
 \label{eq:virial_deformation}
\end{equation}

\subsection{The qNEP Method}
\label{sec:qnep_framework}

qNEP extends the local energy model of Section~\ref{sec:nep_framework} by introducing environment-dependent partial charges \cite{Fan2026qNEP}.
The site energy and raw charge are predicted by two separate outputs of the same hidden layer.
Using the hidden-neuron activations \(a_\mu^i\) defined in Eq.~\eqref{eq:hidden_activation}, the raw charge of atom \(i\) of species \(I\) is given by
\begin{equation}
 \widehat q_i=
 \sum_{\mu=1}^{N_{\mathrm{neu}}}
 w_\mu^{(Q),I}a_\mu^i,
 \label{eq:dual_head}
\end{equation}
where \(w_\mu^{(Q),I}\) are the species-dependent charge-output weights.
For a charge-neutral configuration, the projected charges are obtained by subtracting the mean raw charge,
\begin{equation}
 q_i=\widehat q_i-
 \frac{1}{N_s}\sum_{j=1}^{N_s}\widehat q_j,
 \label{eq:charge_projection}
\end{equation}
which ensures \(\sum_{i=1}^{N_s}q_i=0\).
In vector form, this projection is expressed as
\(\mathbf q=P\widehat{\mathbf q}\), where
\(P=I_{N_s}-\mathbf 1_{N_s}\mathbf 1_{N_s}^{\mathsf T}/N_s\)
is a symmetric projection matrix,
\(I_{N_s}\) is the \(N_s\times N_s\) identity matrix,
and \(\mathbf 1_{N_s}\) is the vector of ones.

The projected charges are used to evaluate the electrostatic contribution to the total potential energy.
For the three-dimensionally periodic configurations considered here, the electrostatic energy is evaluated using the Ewald decomposition into real-space, reciprocal-space, and self-energy contributions \cite{Ewald1921,Fan2026qNEP}.
The real-space contribution is
\begin{equation}
 E_{\mathrm r}=
 \frac{k_{\mathrm e}}{2}
 \sum_{(i,j)\in\mathcal E_{\mathrm R}}
 q_iq_j
 \frac{\operatorname{erfc}(\alpha_{\mathrm{Ew}}r_{ij})}{r_{ij}},
 \label{eq:ewald_real}
\end{equation}
where \(k_{\mathrm e}=1/(4\pi\epsilon_0)\) is the Coulomb constant,
\(\epsilon_0\) is the vacuum permittivity,
and \(\operatorname{erfc}\) is the complementary error function.
The set \(\mathcal E_{\mathrm R}\) contains all directed neighbor pairs within the radial cutoff \(r_{\mathrm c}^{\mathrm R}\), including the relevant periodic images.
The factor \(1/2\) accounts for the double counting of interacting pairs.
The Ewald splitting parameter is chosen as
\(\alpha_{\mathrm{Ew}}=\pi/r_{\mathrm c}^{\mathrm R}\).

The reciprocal lattice vectors are given by
\(\mathbf k=2\pi\mathbf H_s^{-\mathsf T}\mathbf h\),
where \(\mathbf h\in\mathbb Z^3\).
Let \(\mathcal K_+\) contain one representative of each pair
\(\{\mathbf k,-\mathbf k\}\) satisfying
\(0<|\mathbf k|<2\pi\alpha_{\mathrm{Ew}}\).
The reciprocal-space contribution is
\begin{equation}
 E_{\mathrm k}=
 k_{\mathrm e}\sum_{\mathbf k\in\mathcal K_+}
 G_{\mathbf k}|S_{\mathbf q}(\mathbf k)|^2,
 \label{eq:ewald_reciprocal}
\end{equation}
where the structure factor is
\begin{equation}
 S_{\mathbf q}(\mathbf k)=
 \sum_{j=1}^{N_s}
 q_j\exp(-\mathrm i\mathbf k\cdot\mathbf r_j),
 \label{eq:ewald_structure_factor}
\end{equation}
and the reciprocal-space weight is
\begin{equation}
 G_{\mathbf k}=
 \frac{4\pi}{\Omega_s|\mathbf k|^2}
 \exp\!\left(
 -\frac{|\mathbf k|^2}{4\alpha_{\mathrm{Ew}}^2}
 \right).
 \label{eq:ewald_factor}
\end{equation}
Here, \(\mathrm i\) is the imaginary unit,
\(\mathbf r_j\) is the position of atom \(j\) in the reference cell,
and \(\Omega_s=|\det\mathbf H_s|\) is the cell volume.
Since \(S_{\mathbf q}(-\mathbf k)=S_{\mathbf q}^{*}(\mathbf k)\),
the weight in Eq.~\eqref{eq:ewald_factor} accounts for both reciprocal lattice vectors in each pair.
The self-energy correction is
\begin{equation}
 E_{\mathrm{self}}=
 -\frac{k_{\mathrm e}\alpha_{\mathrm{Ew}}}{\sqrt{\pi}}
 \sum_{i=1}^{N_s}q_i^2.
 \label{eq:ewald_energy}
\end{equation}

WPT supports three qNEP modes that differ in the electrostatic contributions included in the total potential energy.
All three modes share the same local energy and charge models and retain the reciprocal-space contribution.
The electrostatic energy for mode \(m\) is expressed as
\begin{equation}
 E_{\mathrm{el}}^{(m)}=
 E_{\mathrm k}
 +\chi_{\mathrm r}^{(m)}E_{\mathrm r}
 +\chi_{\mathrm s}^{(m)}E_{\mathrm{self}},
 \label{eq:electrostatic_energy}
\end{equation}
where \(\chi_{\mathrm r}^{(m)}\) and \(\chi_{\mathrm s}^{(m)}\)
are binary coefficients controlling the inclusion of the real-space and self-energy contributions, respectively.
The coefficient pairs
\((\chi_{\mathrm r}^{(m)},\chi_{\mathrm s}^{(m)})\)
are \((1,1)\), \((0,0)\), and \((0,1)\) for modes 1, 2, and 3, respectively.
The total potential energy is given by the sum of the local energy in Eq.~\eqref{eq:local_energy} and the electrostatic energy,
\begin{equation}
 E_s=E_{s,0}+E_{\mathrm{el}}^{(m)}.
 \label{eq:energy}
\end{equation}

The forces and virials are obtained from the derivatives of the total potential energy according to Eqs.~\eqref{eq:force_prediction} and \eqref{eq:virial_deformation}.
Unlike the case of fixed charges, the partial charges in qNEP depend on the local atomic environment.
Consequently, the derivative of the electrostatic energy with respect to a position or deformation component \(\xi\) consists of two contributions,
\begin{equation}
 \frac{\mathrm d E_{\mathrm{el}}^{(m)}}{\mathrm d\xi}
 =
 \left.
 \frac{\partial E_{\mathrm{el}}^{(m)}}{\partial\xi}
 \right|_{\mathbf q}
 +
 \sum_{i=1}^{N_s}
 \frac{\partial E_{\mathrm{el}}^{(m)}}{\partial q_i}
 \frac{\partial q_i}{\partial\xi}.
 \label{eq:electrostatics_forward_derivative}
\end{equation}
The first term arises from the explicit dependence of the electrostatic energy on the atomic geometry and cell geometry at fixed charges.
The second term accounts for the implicit dependence through the geometry-dependent charges.
At fixed \(\alpha_{\mathrm{Ew}}\), the self-energy contributes only through the second term.

The charge response to atomic displacements also enables the evaluation of the Born effective charge (BEC) tensor, which characterizes the linear response of polarization to atomic displacements \cite{Fan2026qNEP}.
To account for electronic screening, the charges used to evaluate the polarization response are scaled by
\(\gamma=\sqrt{\epsilon_\infty}\),
where \(\epsilon_\infty\) is the isotropic high-frequency relative permittivity.
WPT treats \(\gamma\) as a trainable scalar parameter shared across configurations and optimizes it through the BEC loss.

For periodic systems, the BEC tensor is expressed in terms of relative displacement vectors.
Let \(e=(i_e,j_e)\) denote a directed neighbor pair from a central atom \(i_e\) to a neighbor \(j_e\).
The corresponding relative displacement and local raw-charge derivative are
\(\mathbf r_e=\mathbf r_{i_ej_e}\)
and
\(\mathbf g_e=\nabla_{\mathbf r_e}\widehat q_{i_e}\), respectively.
The unscaled BEC tensor of atom \(i\) is written as
\begin{equation}
 \mathbf Z_i^{(0)}=
 q_i I_3+
 \frac12\sum_e
 (\delta_{i,i_e}-\delta_{i,j_e})
 \mathbf r_e\otimes\mathbf g_e,
 \label{eq:bec_forward}
\end{equation}
where \(\delta_{ij}\) is the Kronecker delta.
The sum includes the local raw-charge derivatives arising from both radial and angular descriptors.
The BEC tensor is then given by
\(\mathbf Z_i=\gamma\mathbf Z_i^{(0)}\),
with the first Cartesian index corresponding to the polarization direction and the second to the atomic displacement direction.
The contributions from the two endpoints of each directed pair cancel when summed over all atoms.
Together with charge neutrality, this ensures that the BEC tensors satisfy the acoustic sum rule
\(\sum_{i=1}^{N_s}\mathbf Z_i=\mathbf 0\).

\subsection{Training Loss and Analytical Gradients}
\label{sec:gradients}

\subsubsection{Total Loss}
\label{sec:total_loss}

For a mini-batch \(\mathcal B\), the training objective is constructed from weighted mean squared errors between the predicted and reference properties.
The energy, force, and virial losses use the energy per atom \(e_s=E_s/N_s\), the atomic force vector \(\mathbf F_{si}\), and the virial components per atom \(v_{s,\alpha\beta}=W_{s,\alpha\beta}/N_s\), respectively.
The six Cartesian virial components are indexed by
\(\mathcal C_6=((x,x),(y,y),(z,z),(x,y),(y,z),(z,x))\).
For any observable \(Y\), the residual is defined as \(\Delta Y=Y-Y^{\mathrm{ref}}\).

Let \(w_s\) denote the configuration weight, \(m_s^E\) the energy-label weight, and \(\omega_{si}^{F}\) the squared force weight associated with the species of atom \(i\).
For the virial loss, \(\omega_{\alpha\beta}^{V}\) is unity for diagonal components and the squared shear weight for off-diagonal components.
Let \(\mathcal B_V\) denote the subset of configurations with reference virials or equivalent stress labels.
The energy, force, and virial losses are
\begin{equation}
 \mathcal L_E=
 \frac{\lambda_E}{|\mathcal B|}
 \sum_{s\in\mathcal B}
 w_s^2m_s^E(\Delta e_s)^2,
 \label{eq:loss_energy}
\end{equation}
\begin{equation}
 \mathcal L_F=
 \frac{\lambda_F}{3\sum_{s\in\mathcal B}N_s}
 \sum_{s\in\mathcal B}
 w_s^2\sum_{i=1}^{N_s}
 \omega_{si}^{F}\|\Delta\mathbf F_{si}\|_2^2,
 \label{eq:loss_force}
\end{equation}
\begin{equation}
 \mathcal L_V=
 \frac{\lambda_V}{6|\mathcal B_V|}
 \sum_{s\in\mathcal B_V}
 w_s^2
 \sum_{(\alpha,\beta)\in\mathcal C_6}
 \omega_{\alpha\beta}^{V}
 (\Delta v_{s,\alpha\beta})^2,
 \label{eq:loss_mechanical}
\end{equation}
where \(\lambda_E\), \(\lambda_F\), and \(\lambda_V\) are the corresponding loss coefficients.
Setting \(m_s^E=0\) removes the energy contribution of configuration \(s\) without changing the normalization factor \(|\mathcal B|\).
The force loss is normalized by the total number of Cartesian force components in the batch, whereas the virial loss averages over the six components of each labeled configuration.

For qNEP, the charge projection in Eq.~\eqref{eq:charge_projection} enforces charge neutrality in the electrostatic calculation.
To constrain the network output before projection, the training loss penalizes the deviation of the raw total charge \(\widehat Q_s=\sum_{i=1}^{N_s}\widehat q_{si}\) from the reference total charge \(Q_s^{\mathrm{ref}}=0\).
The loss can also include BEC residuals for configurations with reference BEC tensors.
Let \(\mathcal B_Z\) denote the subset of configurations with BEC labels.
The charge and BEC losses are
\begin{equation}
 \mathcal L_Q=
 \frac{\lambda_Q}{|\mathcal B|}
 \sum_{s\in\mathcal B}
 w_s^2
 \left(
 \frac{\widehat Q_s-Q_s^{\mathrm{ref}}}{N_s}
 \right)^2,
 \label{eq:loss_charge}
\end{equation}
\begin{equation}
 \mathcal L_Z=
 \frac{\lambda_Z}{9|\mathcal B_Z|}
 \sum_{s\in\mathcal B_Z}
 \frac{w_s^2}{N_s}
 \sum_{i=1}^{N_s}
 \|\Delta\mathbf Z_{si}\|_{\mathrm F}^2,
 \label{eq:loss_bec}
\end{equation}
where \(\lambda_Q\) and \(\lambda_Z\) are the charge and BEC loss coefficients, respectively, and \(\|\cdot\|_{\mathrm F}\) denotes the Frobenius norm.
The BEC loss averages over the atoms and the nine tensor components in each labeled configuration.
The complete data-fitting loss for qNEP is
\begin{equation}
 \mathcal L_{\mathcal B}=
 \mathcal L_E+\mathcal L_F+\mathcal L_V+
 \mathcal L_Q+\mathcal L_Z.
 \label{eq:loss}
\end{equation}
For NEP, only \(\mathcal L_E\), \(\mathcal L_F\), and \(\mathcal L_V\) are included.
Loss terms with zero coefficients or empty labeled subsets are omitted.

\subsubsection{General Gradient Formulation}
\label{sec:general_gradient}

We differentiate the mini-batch loss with respect to the trainable model parameters.
For each property \(Y\), let \(\mathbf y_Y\) denote the vector of its predictions in the current batch.
For a parameter \(\theta_p\), the chain rule gives
\[
 \frac{\partial\mathcal L_{\mathcal B}}{\partial\theta_p}
 =
 \sum_Y\sum_a
 \frac{\partial\mathcal L_{\mathcal B}}{\partial y_{Y,a}}
 \frac{\partial y_{Y,a}}{\partial\theta_p},
\]
where \(a\) indexes the components of \(\mathbf y_Y\).
Defining the loss sensitivity
\(\boldsymbol\rho_Y=\nabla_{\mathbf y_Y}\mathcal L_{\mathcal B}\)
and the parameter Jacobian
\(J_Y=\partial\mathbf y_Y/\partial\boldsymbol\theta\),
the mini-batch gradient can be written as
\begin{equation}
 \nabla_{\boldsymbol\theta}\mathcal L_{\mathcal B}
 =
 \sum_{Y\in\{e,F,v,\widehat Q,Z\}}
 J_Y^{\mathsf T}\boldsymbol\rho_Y.
 \label{eq:vjp}
\end{equation}
Only the properties contributing to the current batch loss are included.
The evaluation of these vector--Jacobian products does not require explicit construction of the full prediction Jacobians.

The energy loss requires first derivatives of the total potential energy with respect to the model parameters.
The force and virial losses additionally require mixed derivatives because the forces and virials are themselves energy derivatives.
From Eqs.~\eqref{eq:force_prediction} and \eqref{eq:virial_deformation}, we obtain
\[
 \frac{\partial\mathbf F_{si}}{\partial\theta_p}
 =
 -\nabla_{\mathbf r_i}
 \frac{\partial E_s}{\partial\theta_p},
\]
and
\[
 \frac{\partial v_{s,\alpha\beta}}{\partial\theta_p}
 =
 -\frac{1}{N_s}
 \left.
 \frac{\partial}{\partial\eta_{\alpha\beta}}
 \frac{\partial E_s}{\partial\theta_p}
 \right|_{\boldsymbol\eta=0}.
\]
The order of geometric and parameter differentiation can be interchanged away from changes in the neighbor and reciprocal-vector sets, with the descriptor scale factors held fixed.

Substituting these derivatives into the force and virial contributions to Eq.~\eqref{eq:vjp} gives
\begin{equation}
 \begin{aligned}
 &\left[
 J_{F,s}^{\mathsf T}\boldsymbol\rho_{F,s}
 +J_{v,s}^{\mathsf T}\boldsymbol\rho_{v,s}
 \right]_p\\
 ={}&
 -\sum_{i=1}^{N_s}
 \boldsymbol\rho_{F,si}^{\mathsf T}
 \nabla_{\mathbf r_i}
 \frac{\partial E_s}{\partial\theta_p}\\
 &-
 \frac{1}{N_s}
 \sum_{(\alpha,\beta)\in\mathcal C_6}
 \rho_{v,s,\alpha\beta}
 \frac{\partial}{\partial\eta_{\alpha\beta}}
 \frac{\partial E_s}{\partial\theta_p},
 \end{aligned}
 \label{eq:force_contraction}
\end{equation}
evaluated at zero deformation.
We combine the force and virial terms in Eq. (\ref{eq:force_contraction}) using the directional derivative operator
\begin{equation}
 \mathcal D_s=
 \sum_{i=1}^{N_s}
 \boldsymbol\rho_{F,si}^{\mathsf T}
 \nabla_{\mathbf r_i}
 +
 \frac{1}{N_s}
 \sum_{(\alpha,\beta)\in\mathcal C_6}
 \rho_{v,s,\alpha\beta}
 \frac{\partial}{\partial\eta_{\alpha\beta}}.
 \label{eq:mechanical_direction}
\end{equation}
Holding the loss sensitivities fixed during differentiation, Eq.~\eqref{eq:force_contraction} becomes
\begin{equation}
 J_{F,s}^{\mathsf T}\boldsymbol\rho_{F,s}
 +
 J_{v,s}^{\mathsf T}\boldsymbol\rho_{v,s}
 =
 -\left.
 \nabla_{\boldsymbol\theta}
 (\mathcal D_sE_s)
 \right|_{\boldsymbol\eta=0}.
 \label{eq:mixed}
\end{equation}

Including the energy contribution, the combined energy, force, and virial loss gradient for configuration \(s\) is
\begin{equation}
 \mathbf G_s^{EFV}
 =
 \left[
 \frac{\rho_{e,s}}{N_s}
 \nabla_{\boldsymbol\theta}E_s
 -
 \mathcal D_s\nabla_{\boldsymbol\theta}E_s
 \right]_{\boldsymbol\eta=0}.
 \label{eq:efv_gradient}
\end{equation}
The factor \(1/N_s\) in the first term follows from the use of energy per atom in the loss.

For NEP, the total energy consists of the local energy \(E_{s,0}\).
For qNEP, it additionally includes the electrostatic energy \(E_{\mathrm{el}}^{(m)}\), as defined in Eq.~\eqref{eq:energy}.
The gradient in Eq.~\eqref{eq:efv_gradient} can therefore be evaluated separately for the local and electrostatic energy contributions.

\subsubsection{Local-Energy Gradients}
\label{sec:local_gradient}

Substituting the local energy
\(E_{s,0}=\sum_iU_i\)
into Eq.~\eqref{eq:efv_gradient} gives
\begin{equation}
 \mathbf G_s^{\mathrm{loc}}
 =
 \sum_{i=1}^{N_s}
 \left[
 \frac{\rho_{e,s}}{N_s}
 \nabla_{\boldsymbol\theta}U_i
 -
 \mathcal D_s\nabla_{\boldsymbol\theta}U_i
 \right]_{\boldsymbol\eta=0}.
 \label{eq:local_gradient}
\end{equation}
The evaluation of the local-energy contribution thus requires the first parameter derivatives of the site energy and their directional derivatives.

The site energy depends on the atomic geometry through the radial and angular descriptors.
To evaluate its directional derivatives, we first consider the action of \(\mathcal D_s\) on the relative displacement vectors.
Let \(\mathbf B_s\) be a \(3\times3\) matrix with components
\((B_s)_{\alpha\beta}=\rho_{v,s,\alpha\beta}/N_s\)
for \((\alpha,\beta)\in\mathcal C_6\), and zero otherwise.
Using the deformation convention of Section~\ref{sec:nep_framework}, we obtain
\[
 \mathcal D_s\mathbf r_{ij}
 =
 \boldsymbol\rho_{F,sj}
 -
 \boldsymbol\rho_{F,si}
 +
 \mathbf B_s^{\mathsf T}\mathbf r_{ij}
\]
at zero deformation.
The first two terms arise from atomic displacements, whereas the third arises from homogeneous deformation.

Let \(\mathbf R_s\) collect the \(3N_s\) Cartesian coordinates.
The directional derivative of an energy parameter derivative can equivalently be expressed as
\begin{equation}
 \begin{aligned}
 &\left.
 \mathcal D_s
 \frac{\partial E_s}{\partial\theta_p}
 \right|_{\boldsymbol\eta=0}\\
 &=
 \left.
 \frac{\mathrm d}{\mathrm d\zeta}
 \frac{\partial E_s(
 \mathbf R_s+\zeta\boldsymbol\rho_{F,s},
 \zeta\mathbf B_s;\boldsymbol\theta)}
 {\partial\theta_p}
 \right|_{\zeta=0},
 \end{aligned}
 \label{eq:directional}
\end{equation}
where the second argument specifies the homogeneous deformation of the atomic positions and cell vectors.
These directional derivatives are evaluated analytically rather than by finite differences.

For a trainable descriptor coefficient \(c\) of the form \(c_{nk}^{IJ,X}\), the site energy depends on \(c\) through the scaled descriptor vector \(\mathbf x^i\).
The first parameter derivative follows from the chain rule,
\[
 \frac{\partial U_i}{\partial c}
 =
 (\nabla_{\mathbf x^i}U_i)^{\mathsf T}
 \frac{\partial\mathbf x^i}{\partial c}.
\]
Applying \(\mathcal D_s\) to this expression gives
\[
 \begin{aligned}
 \mathcal D_s\frac{\partial U_i}{\partial c}
 ={}&
 (\mathcal D_s\nabla_{\mathbf x^i}U_i)^{\mathsf T}
 \frac{\partial\mathbf x^i}{\partial c}\\
 &+
 (\nabla_{\mathbf x^i}U_i)^{\mathsf T}
 \mathcal D_s
 \frac{\partial\mathbf x^i}{\partial c}.
 \end{aligned}
\]
The first term involves the directional change in the network response, whereas the second involves the directional change in the descriptor sensitivity to \(c\).

Defining
\(\dot{\mathbf x}^i=\mathcal D_s\mathbf x^i\)
and
\(\mathsf H_{U_i}=\nabla_{\mathbf x^i}^{2}U_i\),
the mixed derivative becomes
\begin{equation}
 \begin{aligned}
 \mathcal D_s\frac{\partial U_i}{\partial c}
 ={}&
 (\mathsf H_{U_i}\dot{\mathbf x}^i)^{\mathsf T}
 \frac{\partial\mathbf x^i}{\partial c}\\
 &+
 (\nabla_{\mathbf x^i}U_i)^{\mathsf T}
 \mathcal D_s
 \frac{\partial\mathbf x^i}{\partial c}.
 \end{aligned}
 \label{eq:descriptor_chain}
\end{equation}
This expression applies to the expansion coefficients in both the radial and angular channels.

For the single-hidden-layer network defined in Eqs.~\eqref{eq:hidden_activation} and \eqref{eq:site_energy}, the network response is
\[
 \nabla_{\mathbf x^i}U_i
 =
 \sum_{\mu=1}^{N_{\mathrm{neu}}}
 w_\mu^{(1),I}
 \left[1-(a_\mu^i)^2\right]
 \mathbf w_\mu^{(0),I},
\]
where \(\mathbf w_\mu^{(0),I}\) is the column vector of input weights associated with hidden neuron \(\mu\).
Differentiating this response along \(\dot{\mathbf x}^i\) gives
\[
 \begin{aligned}
 \mathsf H_{U_i}\dot{\mathbf x}^i
 =-2\sum_{\mu=1}^{N_{\mathrm{neu}}}
 &w_\mu^{(1),I}a_\mu^i
 \left[1-(a_\mu^i)^2\right]\\
 &\times\mathbf w_\mu^{(0),I}
 \left[
 (\mathbf w_\mu^{(0),I})^{\mathsf T}
 \dot{\mathbf x}^i
 \right].
 \end{aligned}
\]
The Hessian--vector product can therefore be evaluated without explicitly constructing the descriptor-space Hessian.

For a neural-network parameter, the scaled descriptor vector is independent of that parameter.
The corresponding first and mixed derivatives are obtained by differentiating the network output and its response along the same geometric direction.

These derivatives provide the local-energy contribution in Eq.~\eqref{eq:local_gradient}.
The same derivation applies to the raw charge output by replacing \(U_i\) with \(\widehat q_i\), providing the charge parameter derivatives and their directional derivatives required for qNEP.

\subsubsection{Electrostatic-Energy and Charge Gradients}
\label{sec:electrostatic_gradient}

For qNEP, the gradient additionally contains contributions from the electrostatic energy and the raw total-charge constraint.
For configuration \(s\), the quantities to be evaluated are
\begin{equation}
 \begin{aligned}
 \mathbf G_s^{\mathrm{el},Q}
 ={}&
 \frac{\rho_{e,s}}{N_s}
 \nabla_{\boldsymbol\theta}E_{\mathrm{el}}^{(m)}
 -
 \nabla_{\boldsymbol\theta}
 (\mathcal D_sE_{\mathrm{el}}^{(m)})\\
 &+
 \nabla_{\boldsymbol\theta}\mathcal L_{Q,s},
 \end{aligned}
 \label{eq:electrostatic_gradient}
\end{equation}
where \(\mathcal L_{Q,s}\) denotes the contribution of configuration \(s\) to Eq.~\eqref{eq:loss_charge}, and all terms are evaluated at zero deformation.

The real-space, reciprocal-space, and self-energy contributions defined in Section~\ref{sec:qnep_framework} are quadratic functions of the projected charges at fixed geometry.
The electrostatic energy can therefore be written as
\begin{equation}
 E_{\mathrm{el}}^{(m)}
 =
 \frac12\mathbf q^{\mathsf T}K_m\mathbf q,
 \label{eq:charge_quadratic}
\end{equation}
where \(K_m\) is the symmetric electrostatic Hessian with respect to the projected charges treated as independent variables.
It depends on the geometry and the electrostatic mode.

Differentiation with respect to the projected charges gives
\[
 \nabla_{\mathbf q}E_{\mathrm{el}}^{(m)}
 =K_m\mathbf q.
\]
Using the symmetric projection
\(\mathbf q=P\widehat{\mathbf q}\),
the derivative with respect to the raw charges becomes
\begin{equation}
 \boldsymbol\psi_q
 \equiv
 \nabla_{\widehat{\mathbf q}}E_{\mathrm{el}}^{(m)}
 =
 PK_m\mathbf q.
 \label{eq:charge_operator}
\end{equation}
The corresponding Hessian with respect to the raw charges is \(PK_mP\).

The energy and total-charge losses can now be differentiated through the raw charge output.
Holding the site-energy output fixed, their combined sensitivity to the raw charges is
\begin{equation}
 \begin{aligned}
 \nabla_{\widehat{\mathbf q}}
 (\mathcal L_E+\mathcal L_Q)
 ={}&
 \frac{\rho_{e,s}}{N_s}
 \boldsymbol\psi_q\\
 &+
 \frac{
 2\lambda_Qw_s^2
 (\widehat Q_s-Q_s^{\mathrm{ref}})
 }{|\mathcal B|N_s^2}
 \mathbf 1_{N_s}.
 \end{aligned}
 \label{eq:charge_adjoint}
\end{equation}
Contracting this sensitivity with
\(J_{\widehat{\mathbf q}}^{\mathsf T}\)
gives the first and third terms in Eq.~\eqref{eq:electrostatic_gradient}.

The remaining force and virial contribution requires the parameter derivative of
\(\mathcal D_sE_{\mathrm{el}}^{(m)}\).
Applying \(\mathcal D_s\) to Eq.~\eqref{eq:charge_quadratic} gives
\[
 \begin{aligned}
 \mathcal D_sE_{\mathrm{el}}^{(m)}
 ={}&
 \frac12\mathbf q^{\mathsf T}
 (\mathcal D_sK_m)\mathbf q\\
 &+
 (\mathcal D_s\mathbf q)^{\mathsf T}
 K_m\mathbf q.
 \end{aligned}
\]
The first term describes the directional change in the electrostatic interactions at fixed charges, whereas the second describes the contribution from the directional change in the projected charges.

For compactness, we define
\(K_{\mathcal D_s}=\mathcal D_sK_m\)
and
\(\mathbf u_{\mathcal D_s}
=\mathcal D_s\mathbf q
=P\mathcal D_s\widehat{\mathbf q}\).
Since \(K_m\) and \(K_{\mathcal D_s}\) are independent of the trainable parameters at fixed geometry and fixed loss sensitivities, differentiation with respect to \(\boldsymbol\theta\) gives
\begin{equation}
 \begin{aligned}
 -\nabla_{\boldsymbol\theta}
 (\mathcal D_sE_{\mathrm{el}}^{(m)})
 ={}&
 -J_{\widehat{\mathbf q}}^{\mathsf T}P
 \bigl(
 K_{\mathcal D_s}\mathbf q+
 K_m\mathbf u_{\mathcal D_s}
 \bigr)\\
 &-
 J_{\mathcal D_s\widehat{\mathbf q}}^{\mathsf T}
 \boldsymbol\psi_q.
 \end{aligned}
 \label{eq:electrostatics_reverse}
\end{equation}
The first contraction propagates the directional changes in the electrostatic interactions and projected charges through the raw charge output.
The second propagates through the directional derivative of the raw charge output.

The charge-output derivatives and their directional derivatives are evaluated using the procedure described in Section~\ref{sec:local_gradient}.
Only the actions of \(K_m\) and \(K_{\mathcal D_s}\) on charge vectors are required, rather than explicit construction of these matrices.
The same formulation applies to all three qNEP modes through the mode-dependent electrostatic operator \(K_m\).

\subsubsection{Born Effective Charge Gradients}
\label{sec:bec_gradient}

The remaining contribution to the qNEP loss gradient arises from the BEC loss.
According to Eq.~\eqref{eq:bec_forward}, the BEC tensors depend on the projected charges, the local raw-charge derivatives \(\mathbf g_e\), and the dielectric scale \(\gamma\).
For a labeled configuration \(s\), let \(\mathcal L_{Z,s}\) denote its contribution to Eq.~\eqref{eq:loss_bec}.
Applying the chain rule to these intermediate quantities gives
\begin{equation}
 \begin{aligned}
 \nabla_{\boldsymbol\theta}\mathcal L_{Z,s}
 ={}&
 J_{\widehat{\mathbf q}}^{\mathsf T}
 \left.
 \nabla_{\widehat{\mathbf q}}
 \mathcal L_{Z,s}
 \right|_{\mathrm{diag}}\\
 &+
 \sum_e
 J_{\mathbf g_e}^{\mathsf T}
 \nabla_{\mathbf g_e}\mathcal L_{Z,s}\\
 &+
 \frac{\partial\mathcal L_{Z,s}}{\partial\gamma}
 \nabla_{\boldsymbol\theta}\gamma.
 \end{aligned}
 \label{eq:bec_gradient}
\end{equation}
The first term represents the dependence through the diagonal charge contribution, the second through the local charge derivatives, and the third through the dielectric scale.

To evaluate these contributions, we first differentiate the BEC loss with respect to the predicted BEC tensors.
From Eq.~\eqref{eq:loss_bec}, we obtain
\[
 \frac{\partial\mathcal L_{Z,s}}
 {\partial\mathbf Z_i}
 =
 \frac{2\lambda_Zw_s^2}
 {9|\mathcal B_Z|N_s}
 \Delta\mathbf Z_i,
\]
where the configuration index \(s\) is omitted from the atomic quantities for clarity.
We denote this sensitivity by
\(\mathbf R_i^Z
=\partial\mathcal L_{Z,s}/\partial\mathbf Z_i\).

The diagonal contribution to the BEC tensor is \(\gamma q_i I_3\).
Its derivative with respect to the projected charge \(q_i\) gives
\[
 \left.
 \frac{\partial\mathcal L_{Z,s}}{\partial q_i}
 \right|_{\mathrm{diag}}
 =
 \gamma\operatorname{tr}\mathbf R_i^Z.
\]
Propagating this sensitivity through the charge-neutrality projection gives
\begin{equation}
 \left.
 \nabla_{\widehat{\mathbf q}}
 \mathcal L_{Z,s}
 \right|_{\mathrm{diag}}
 =
 \gamma P
 \bigl[
 \operatorname{tr}\mathbf R_i^Z
 \bigr]_{i=1}^{N_s},
 \label{eq:bec_diagonal}
\end{equation}
where the bracketed vector contains one matrix trace per atom.

For the local charge-derivative contribution, each directed neighbor pair \(e=(i_e,j_e)\) contributes
\(\gamma\mathbf r_e\otimes\mathbf g_e/2\)
and
\(-\gamma\mathbf r_e\otimes\mathbf g_e/2\)
to the BEC tensors of its two endpoints, respectively.
Differentiating these contributions with respect to \(\mathbf g_e\) gives
\begin{equation}
 \nabla_{\mathbf g_e}\mathcal L_{Z,s}
 =
 \frac{\gamma}{2}
 \bigl(
 \mathbf R_{i_e}^Z-\mathbf R_{j_e}^Z
 \bigr)^{\mathsf T}
 \mathbf r_e.
 \label{eq:bec_adjoints}
\end{equation}
Because \(\mathbf g_e=\nabla_{\mathbf r_e}\widehat q_{i_e}\), its parameter derivative involves mixed derivatives of the raw charge output with respect to the relative displacement and model parameters.
The contraction with \(\nabla_{\mathbf g_e}\mathcal L_{Z,s}\) can therefore be evaluated using the same local mixed-derivative procedure described in Section~\ref{sec:local_gradient}.
Unlike the diagonal contribution, this term does not require an additional charge-neutrality projection.

Finally, differentiating
\(\mathbf Z_i=\gamma\mathbf Z_i^{(0)}\)
with respect to the dielectric scale gives
\begin{equation}
 \frac{\partial\mathcal L_{Z,s}}{\partial\gamma}
 =
 \sum_{i=1}^{N_s}
 \langle
 \mathbf R_i^Z,\mathbf Z_i^{(0)}
 \rangle_{\mathrm F},
 \label{eq:bec_dielectric}
\end{equation}
where \(\langle\cdot,\cdot\rangle_{\mathrm F}\) denotes the Frobenius inner product.

Substituting these three sensitivities into Eq.~\eqref{eq:bec_gradient} completes the evaluation of the BEC loss gradient.

Combining the local-energy, electrostatic, total-charge, and BEC contributions, the complete mini-batch gradient for qNEP is
\begin{equation}
 \nabla_{\boldsymbol\theta}\mathcal L_{\mathcal B}
 =
 \sum_{s\in\mathcal B}
 \left(
 \mathbf G_s^{\mathrm{loc}}
 +
 \mathbf G_s^{\mathrm{el},Q}
 \right)
 +
 \sum_{s\in\mathcal B_Z}
 \nabla_{\boldsymbol\theta}\mathcal L_{Z,s}.
 \label{eq:complete_gradient}
\end{equation}
For NEP, only the local-energy contribution is retained.
The contributions from the site-energy and charge outputs are accumulated for the shared hidden-layer and descriptor parameters.
These analytical contractions provide the complete mini-batch gradients for NEP and all three qNEP modes without explicitly constructing the full prediction Jacobians.

\subsection{Parameter Optimization with AdamW}
\label{sec:schedule}

At update \(t\), AdamW uses the gradient of the mini-batch loss in Eq.~\eqref{eq:vjp}, evaluated at the current parameter vector \(\boldsymbol\theta_{t-1}\) \cite{Loshchilov2019AdamW}.
Let \(\mathbf g_t\) denote the gradient supplied to the optimizer after any norm clipping.
The first- and second-moment estimates are initialized as \(\mathbf m_0=\mathbf v_0=\mathbf 0\) and updated as
\begin{align}
 \mathbf m_t&=\beta_1\mathbf m_{t-1}+(1-\beta_1)\mathbf g_t, \label{eq:adam_first_moment}\\
 \mathbf v_t&=\beta_2\mathbf v_{t-1}+(1-\beta_2)\mathbf g_t^{\odot 2}. \label{eq:adam_second_moment}
\end{align}
The bias-corrected estimates are
\begin{align}
 \widehat{\mathbf m}_t&=\frac{\mathbf m_t}{1-\beta_1^t}, \label{eq:adam_first_bias_correction}\\
 \widehat{\mathbf v}_t&=\frac{\mathbf v_t}{1-\beta_2^t}. \label{eq:adam_second_bias_correction}
\end{align}
With learning rate \(\eta_t\) and weight-decay coefficient \(d\), the parameter update is
\begin{equation}
 \boldsymbol\theta_t=(1-\eta_t d)\boldsymbol\theta_{t-1}
 -\eta_t\frac{\widehat{\mathbf m}_t}{\sqrt{\widehat{\mathbf v}_t}+\epsilon}.
 \label{eq:adam_update}
\end{equation}
The square, square root, and division are applied componentwise.
The default moment coefficients are \(\beta_1=0.9\) and \(\beta_2=0.999\), and \(\epsilon=10^{-8}\) stabilizes the denominator.
The factor \(1-\eta_t d\) applies weight decay directly to the parameters, independently of the moment estimates.

By default, WPT maintains an exponential moving average of the model parameters with a decay coefficient of \(\tau=0.99\).
Starting from \(\widetilde{\boldsymbol\theta}_0=\boldsymbol\theta_0\), the average is updated as
\begin{equation}
 \widetilde{\boldsymbol\theta}_t=\tau\widetilde{\boldsymbol\theta}_{t-1}+(1-\tau)\boldsymbol\theta_t.
 \label{eq:parameter_ema}
\end{equation}
The epoch evaluation uses the averaged parameters.
For the parameter vector being evaluated, the global energy bias \(b^{(1)}\) is calibrated separately.
Since Eq.~\eqref{eq:site_energy} contains \(-b^{(1)}\) for each atom, increasing \(b^{(1)}\) by the weighted mean per-atom energy residual centers the residuals under the weights \(w_s^2m_s^E\).

\subsection{GPU Implementation of WPT}
\label{sec:implementation}

\begin{figure}[!htbp]
  \centering
  \includegraphics[width=\linewidth,height=0.70\textheight,keepaspectratio]{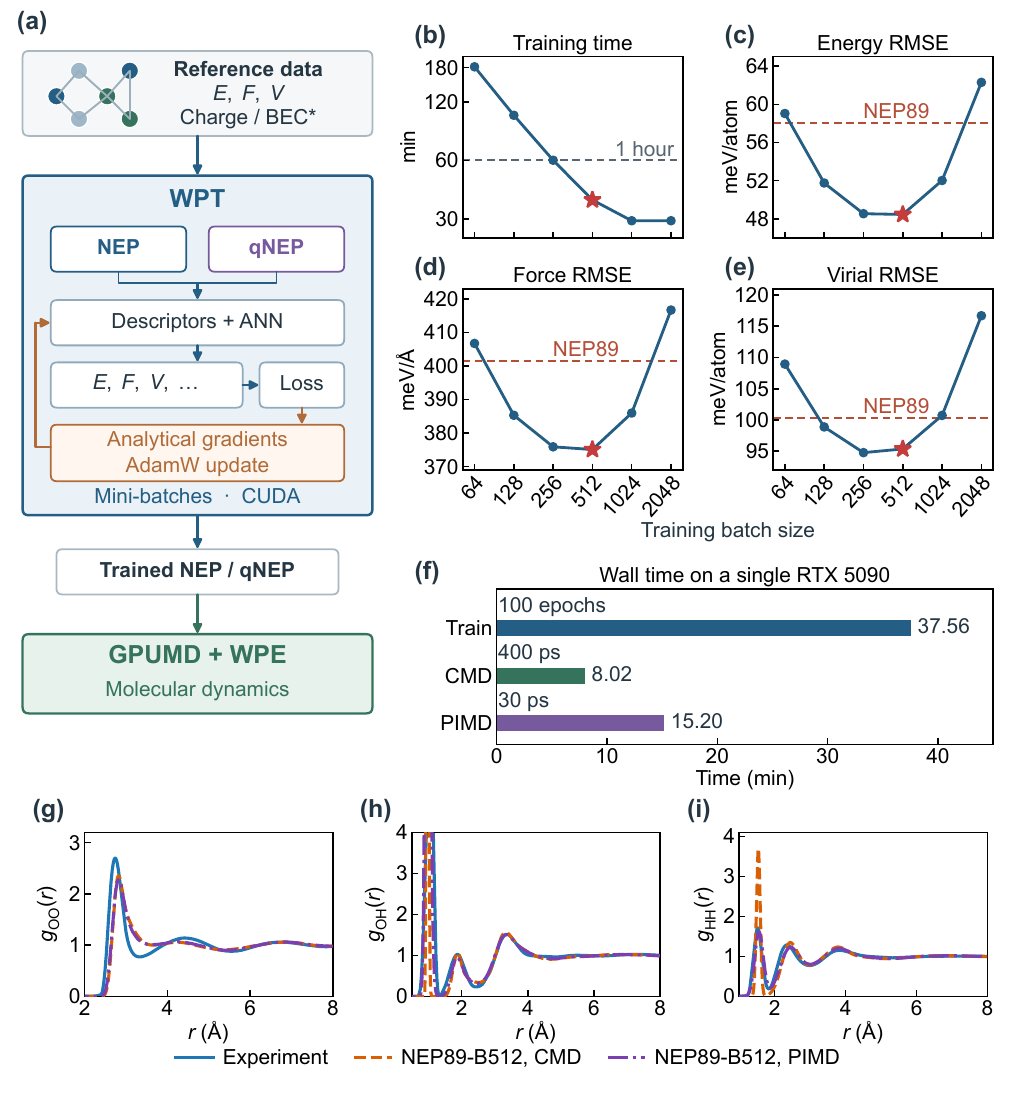}
  \caption{Single-GPU WPT workflow and application to the original NEP89 dataset.
  (a) Mini-batch training for NEP and qNEP, from reference labels to analytical gradients and AdamW updates.
  The asterisk marks charge and BEC information used for qNEP when available.
  (b) Training wall times for six 100-epoch runs on the original NEP89 dataset.
(c--e) Training-set energy, force, and virial RMSEs for the best checkpoints.
Dashed lines mark 60~min in (b) and the NEP89 reference RMSEs in (c--e).
The red star marks the batch-512 run, whose best checkpoint is denoted NEP89-B512.
  (f) Wall times for training and for CMD and PIMD with NEP89-B512 on a single RTX 5090.
  (g--i) O-O, O-H, and H-H RDFs from the same simulations, compared with the experimental reference \cite{Soper2000Water}.}
  \label{fig:architecture}
\end{figure}

\Cref{fig:architecture}(a) shows how WPT carries out a training update on a single GPU.
The forward kernels evaluate the radial and angular descriptors and use them to compute site energies.
In qNEP, the network also predicts the raw charges, which are projected before evaluating the electrostatic energy.
The energy, force, virial, and charge-response predictions are compared with the available reference labels to obtain the loss sensitivities in Eq.~\eqref{eq:vjp}.

The gradient kernels use these sensitivities and the intermediates from the forward calculation to accumulate derivatives directly with respect to the fitted parameters.
The parameters, gradients, and AdamW moments reside on the GPU, and device workspaces are reused across batches.
If one update is computed over several smaller batches, each loss-term gradient is weighted by the smaller batch's share of the corresponding normalization count.
For the force term, this is the fraction of Cartesian force components represented by that smaller batch.
AdamW then updates the parameters using the accumulated gradient.

At the end of each epoch, WPT evaluates the training set, computes error statistics for each batch on the GPU, and combines them to obtain the training metrics.
WPT exports trained potentials in a GPUMD-compatible format for prediction and MD.
\Cref{fig:architecture}(b--e) shows training times and training-set root mean square errors (RMSEs) for the original NEP89 dataset. \Cref{fig:architecture}(f--i) shows the wall times and liquid-water RDFs for the best checkpoint from the batch-512 run.

\section{Training Efficiency and Fitting Accuracy}
\label{sec:training_results}

\subsection{Effects of Batch Size and Weight Decay}
\label{sec:water_results}

We examine how batch size and AdamW weight decay affect training time and generalization by fitting NEP to MB-pol water \cite{Medders2014MBpol, Xu2025Water, Zhai2023MBpol}.
All runs use the same model architecture and disjoint training and test sets of 1,250 and 103,352 configurations, respectively.

The radial and angular cutoff radii are 6 and 4~\AA, the maximum descriptor orders are 9 and 7, and the basis expansion orders are 12 and 8, respectively.
The angular representation includes three-body terms up to \(\ell_{\max}^{\mathrm{3b}}=4\) and the four-body invariant \(q_{222}\).
Each element has a network with 60 hidden neurons.
On an RTX 5090, we train all 63 combinations of nine batch sizes from 1 to 256 in powers of two and seven weight-decay coefficients of \(0\), \(10^{-4}\), \(10^{-3}\), \(2\times10^{-3}\), \(3\times10^{-3}\), \(3.5\times10^{-3}\), and \(5\times10^{-3}\).
One candidate, reported as \(3.5\times10^{-3}\), is obtained by squaring GPUMD's default \(L_2\) regularization coefficient for this model \cite{Xu2025GPUMD4}.
Each run follows a two-stage schedule with 400 planned epochs per stage.
The first stage starts at a learning rate of 0.01 and uses loss weights of 1 for forces and 0.01 for energy.
The second stage starts at 0.001 and increases the relative emphasis on energy, with loss weights of 0.05 for forces and 1 for energy.
The virial loss has zero weight in both stages.
This benchmark and the multi-system fits below use a plateau scheduler with a reduction factor of 0.7 and a patience of 15 epochs.

To assess whether weight decay mitigates overfitting, we compare the training and test errors across the grid of settings.
Alongside the RMSEs, we compute two statistics on each set to characterize large force errors.
The first is the sum of absolute errors over Cartesian force components whose absolute errors exceed 1~eV/\AA, and the second is the maximum absolute error over all force components.
To track how weight decay affects the magnitude of the fitted parameters, we also compute the root mean square (RMS) of 7,048 model parameters, excluding the global output bias, descriptor scaling factors, and elemental reference energy coefficients.

\begin{figure}[!t]
  \centering
  \includegraphics[width=\linewidth]{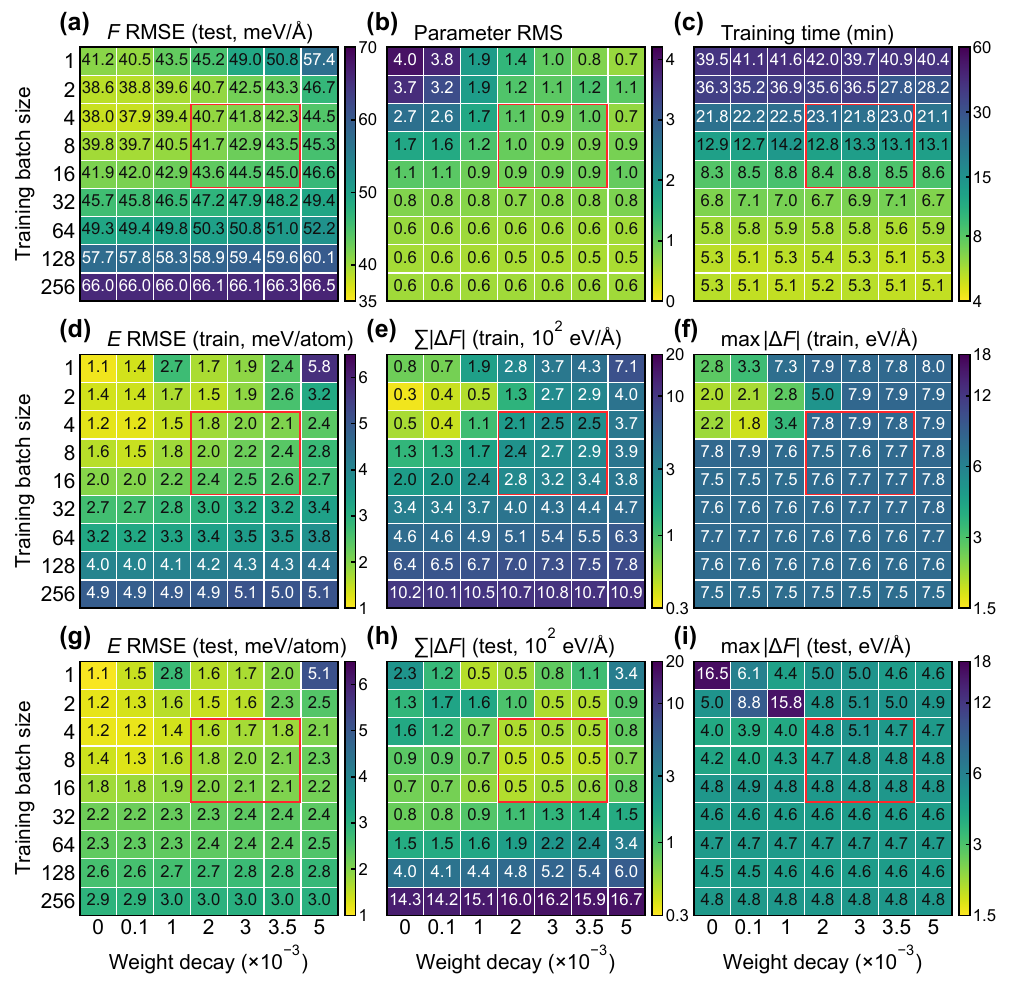}
  \caption{Effect of batch size and AdamW weight decay on NEP fitting for MB-pol water.
  Panels (a--c) show the test-set force RMSE, parameter RMS, and training time, respectively.
  Panels (d--f) show the training-set energy RMSE, the sum of absolute errors over force components with an absolute error above 1~eV/\AA, and the maximum absolute force-component error, respectively.
  Panels (g--i) show the corresponding test-set metrics. The sums in (e, h) are given in units of \(10^2\)~eV/\AA.
  Red boxes highlight batch sizes of 4, 8, and 16 and weight-decay coefficients of \(2\times10^{-3}\), \(3\times10^{-3}\), and \(3.5\times10^{-3}\).}
  \label{fig:water_batch_wd}
\end{figure}

At fixed weight decay, increasing the batch size beyond 4 raises the test-set force RMSE, and the time savings diminish at larger batch sizes, as shown in \Cref{fig:water_batch_wd}(a, c).
At a weight decay of \(10^{-4}\), increasing the batch size from 4 to 16 reduces training time from 22.2 to 8.5~min and raises the test-set force RMSE from 37.9 to 42.0~\forceunit.
Batch sizes of 128 and 256 both take approximately 5.1~min, with test-set force RMSEs of 57.8 and 66.0~\forceunit, respectively.
At a fixed batch size of 4, increasing the weight decay from \(10^{-4}\) to \(2\times10^{-3}\) reduces the parameter RMS from 2.6 to 1.1.
As shown in \Cref{fig:water_batch_wd}(a, b, e, h, i), the sum of absolute force errors above the threshold increases from 42.9 to 205.7~eV/\AA{} on the training set and decreases from 122.0 to 50.2~eV/\AA{} on the test set, even as the test-set force RMSE and maximum absolute error increase.

The six settings in the upper-left corner, with batch sizes of 1, 2, and 4 and weight decays of 0 and \(10^{-4}\), illustrate how low training errors and relatively low test-set RMSEs can coexist with large individual test errors.
At batch size 1 with zero weight decay, for example, the test-set force RMSE is 41.2~\forceunit, and the largest absolute force error reaches 16.5~eV/\AA.
Such large errors occur in only a small fraction of the force components and can therefore be obscured by the RMSE over the full test set.
Their occurrence alongside low training errors is consistent with overfitting under weak regularization.
Within the red boxes, the test-set sum above the threshold ranges from 45.4 to 57.0~eV/\AA, and the maximum absolute error ranges from 4.7 to 5.1~eV/\AA.

To account for both the frequency and magnitude of large force errors, we use the sum of absolute force-component errors above 1~eV/\AA{} as the model selection criterion.
The model trained with batch size 8 and weight decay \(3\times10^{-3}\) gives the lowest test-set sum above the threshold, with a training time of 13.3~min and a test-set force RMSE of 42.9~\forceunit.
We use this model, denoted NEP-WPT, for the liquid-water simulations in \Cref{sec:md}.
The batch sizes in the red boxes correspond to approximately 80--310 parameter updates per epoch for this dataset.

\subsection{Training Across Materials and GPU Architectures}
\label{sec:multi_results}

\begin{figure}[!htbp]
  \centering
  \includegraphics[width=\linewidth]{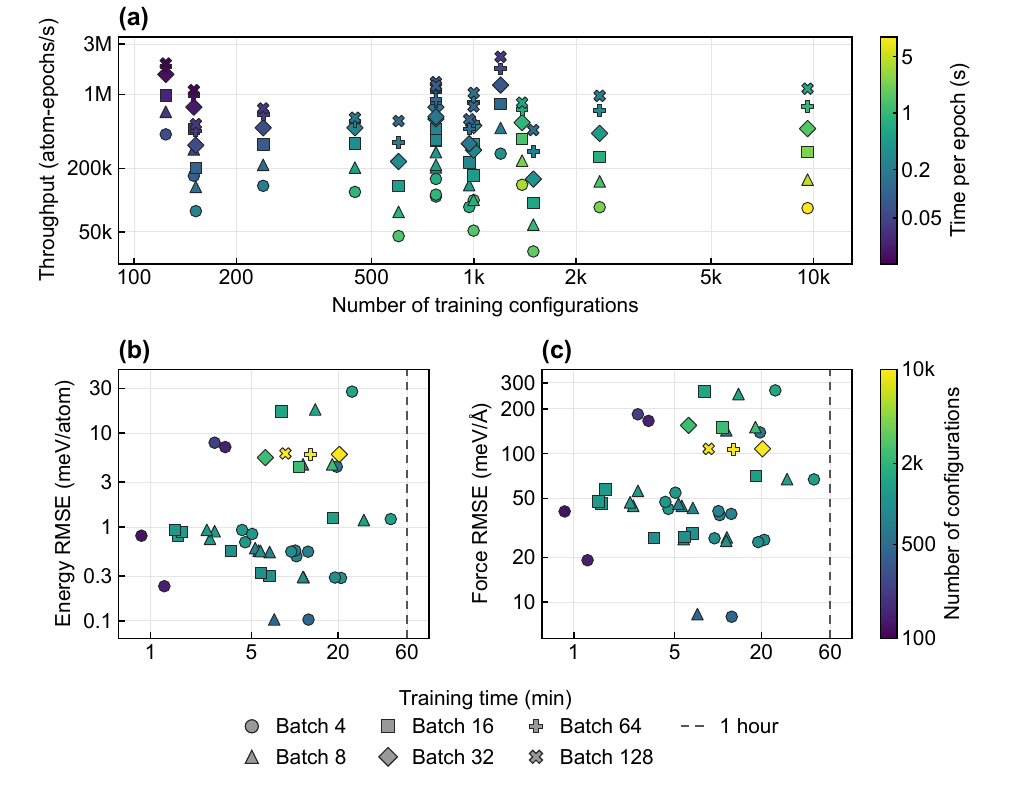}
  \caption{Single-GPU training across materials systems on an RTX 5090.
  Panel (a) shows throughput in single-stage, 100-epoch runs versus training-set size, colored by time per epoch.
  At each batch size, the displayed throughput for the three CsPb-halide cases is their mean, and the displayed epoch time is derived from that mean and their common atom count.
  Panels (b, c) show the training-set energy and force RMSEs versus WPT training time for the 44 selected two-stage fits.
  Color indicates training-set size, marker shape indicates batch size, and the vertical line marks 60~min.}
 
  \label{fig:multisystem}
\end{figure}

Following the batch-size study on MB-pol water, we assess WPT on the 19 datasets listed in \Cref{tab:case_sources}.
They span elemental solids, compounds, alloys, heterostructures, and liquids, and range from 124 configurations for PbTe to 9,615 for Pd-Cu-Ni-P.
The water datasets include configurations labeled using density functional theory (DFT) with the strongly constrained and appropriately normed (SCAN) functional \cite{Sun2015SCAN}.
We fit a separate NEP4 potential to each dataset. \Cref{tab:case_fits} summarizes the model settings and fitting results shown in \Cref{fig:multisystem}(b, c).
We use short runs to compare throughput and longer fits to assess the training time and accuracy attainable in practice.
Because some of the original datasets contain overlapping training and test geometries, we use training-set RMSEs to assess fitting accuracy.

We first measure throughput in single-stage, 100-epoch runs at six batch sizes from 4 to 128.
Of the 114 RTX 5090 runs underlying \Cref{fig:multisystem}(a), 113 average less than 5~s per epoch and 100 average less than 1~s per epoch.
To determine what fitting accuracy can be attained within a practical training time, we then run longer fits using the two-stage schedule of \Cref{sec:water_results}.
We set the weight decay to \(3\times10^{-3}\) and choose batch sizes that typically give 50--500 parameter updates per epoch.
When virials are fitted, their loss weights are 0.01 and 0.2 in the first and second stages, respectively.
The other fits use a virial weight of zero.
The 44 fits shown in \Cref{fig:multisystem}(b, c) all take less than one hour on a single RTX 5090, with a maximum training time of 46.3~min.
Their median training-set RMSEs are 0.8~\energyunit{} for energy and 46.6~\forceunit{} for forces.
For example, increasing the batch size from 32 to 128 for Pd-Cu-Ni-P reduces training time from 20.4 to 8.6~min, with nearly identical force RMSEs of 107.8 and 107.7~\forceunit, respectively.

\begin{table}[!htbp]
  \centering
  \small
  \caption{Source datasets for the multi-system benchmark. Configuration and atom counts refer to the training sets.}
  \label{tab:case_sources}
  \begin{tabular*}{\linewidth}{@{\extracolsep{\fill}}p{0.28\linewidth}lrrl@{}}
    \toprule
    Material or system & Material type & Configurations & Atoms & References \\
    \midrule
  qH-C$_{60}$ & Molecular solid & 152 & 20,040 & \cite{Dong2023Fullerene} \\
  Silica & Oxide & 2,348 & 205,760 & \cite{Liang2023Silica, Erhard2022Silica} \\
  CsPbBr$_3$ & Halide perovskite & 1,200 & 96,000 & \cite{Shi2023CsPbX} \\
  CsPbCl$_3$ & Halide perovskite & 1,200 & 96,000 & \cite{Shi2023CsPbX} \\
  CsPbI$_3$ & Halide perovskite & 1,200 & 96,000 & \cite{Shi2023CsPbX} \\
  Liquid water & Liquid & 1,388 & 532,992 & \cite{Xu2023Water,Zhang2021WaterPhase} \\
  qH-C$_{60}$ & Molecular solid & 240 & 28,800 & \cite{Ying2023Fullerene} \\
  HKUST-1 & Metal-organic framework & 774 & 120,744 & \cite{Ying2023MOF} \\
  MOF-5 & Metal-organic framework & 774 & 82,044 & \cite{Ying2023MOF} \\
  ZIF-8 & Metal-organic framework & 774 & 106,812 & \cite{Ying2023MOF} \\
  Pd-Cu-Ni-P & Metallic alloy & 9,615 & 736,798 & \cite{Zhao2023PdCuNiP} \\
  $\beta$-Ga$_2$O$_3$ & Crystalline oxide & 1,000 & 160,000 & \cite{Wang2024GalliumOxide} \\
  $\kappa$-Ga$_2$O$_3$ & Crystalline oxide & 999 & 79,920 & \cite{Wang2024GalliumOxide} \\
  PbTe & Compound semiconductor & 124 & 26,784 & \cite{Wu2024ForceErrors} \\
  Si & Elemental semiconductor & 970 & 62,080 & \cite{Wu2024ForceErrors} \\
  MoSe$_2$/WSe$_2$ & Layered heterostructure & 150 & 16,200 & \cite{Wu2025Superlattice} \\
  LiH & Ionic solid & 447 & 111,750 & \cite{Ying2025PIMD} \\
  Liquid water & Liquid & 601 & 67,602 & \cite{Xu2025Water} \\
  Cu-C & Metal-carbon system & 1,498 & 59,728 & \cite{Kang2026Lubrication} \\
    \bottomrule
  \end{tabular*}
\end{table}

\begin{figure}[!t]
  \centering
  \includegraphics[width=\linewidth]{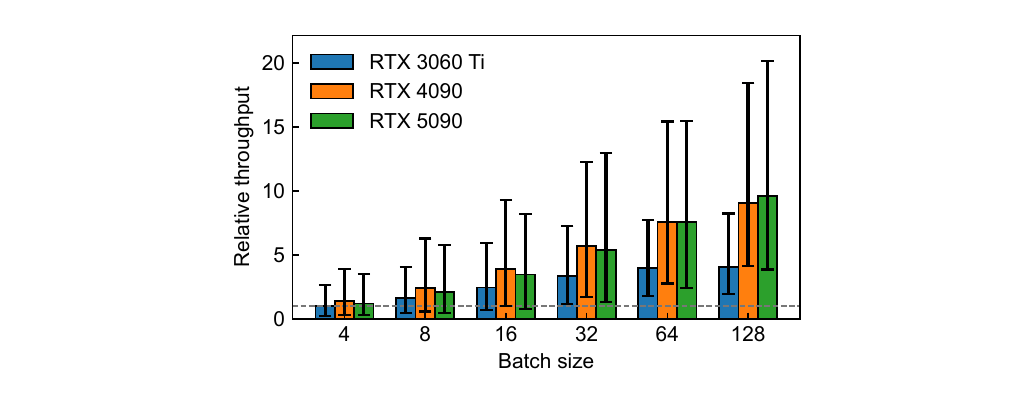}
  \caption{Relative throughput of 100-epoch runs for the 19 systems evaluated on all three GPUs.
  Bars show the mean throughput across systems, normalized by the RTX 3060 Ti mean at batch size 4 (\(1.2\times10^{5}\)~atom-epoch/s).
  Whiskers indicate the minimum and maximum across systems in each group.}
  \label{fig:cross_gpu}
\end{figure}

We repeat the 100-epoch benchmark on the RTX 3060 Ti and RTX 4090, comparing the three GPUs on the same 19 systems at all six batch sizes (\Cref{fig:cross_gpu}).
At batch size 4, the RTX 3060 Ti achieves 72\% of the mean throughput of the RTX 4090 and 82\% of that of the RTX 5090.
This relatively small gap is consistent with the limited parallel workload at small batch sizes.
At batch size 128, the RTX 4090 and RTX 5090 achieve 2.2 and 2.4 times the mean throughput of the RTX 3060 Ti, respectively.
The LiH fit illustrates how the gap widens.
The RTX 3060 Ti reaches 95\% of the RTX 5090 throughput at batch size 4, and the RTX 5090 reaches 2.6 times the RTX 3060 Ti throughput at batch size 128.
At the two largest batch sizes tested, 64 and 128, the mean throughputs of the RTX 4090 and RTX 5090 differ by less than 7\%.

\begin{table}[!htbp]
  \centering
  \small
  \setlength{\tabcolsep}{3.5pt}
  \caption{Fitting results by system on an RTX 5090. Each pair of values for the cutoff radius \(r_{\mathrm c}\), maximum descriptor order \(n_{\max}\), and basis expansion order \(N_{\mathrm{bas}}\) gives the radial and angular settings, respectively. \(N_{\mathrm{neu}}\) is the number of hidden neurons per element. Energy and force RMSEs are evaluated on the training sets.}
  \label{tab:case_fits}
  \begin{tabular*}{\linewidth}{@{\extracolsep{\fill}}p{0.22\linewidth}lccccrrr@{}}
    \toprule
    Material or system & Batch size & \(r_{\mathrm c}\) & \(n_{\max}\) & \(N_{\mathrm{bas}}\) & \(N_{\mathrm{neu}}\) & Time (min) & Energy & Force \\
     & & (\AA) & & & & & (\energyunit) & (\forceunit) \\
    \midrule
  qH-C$_{60}$ & 4 & 7/4 & 10/8 & 10/8 & 50 & 3.3 & 7.1 & 166.2 \\
  Silica & 8, 16, 32 & 6/4 & 8/8 & 8/8 & 80 & 6.3--18.2 & 4.4--5.5 & 150.7--155.0 \\
  CsPbBr$_3$ & 4, 8, 16 & 5/4 & 8/4 & 10/8 & 50 & 1.6--4.5 & 0.7--0.8 & 42.5--46.3 \\
  CsPbCl$_3$ & 4, 8, 16 & 5/4 & 8/4 & 10/8 & 50 & 1.7--5.1 & 0.8--0.9 & 54.6--57.4 \\
  CsPbI$_3$ & 4, 8, 16 & 5/4 & 8/4 & 10/8 & 50 & 1.5--4.3 & 0.9 & 47.0--47.5 \\
  Liquid water & 4, 8, 16 & 6/4 & 9/7 & 9/7 & 100 & 18.3--46.3 & 1.2--1.3 & 67.0--70.8 \\
  qH-C$_{60}$ & 4 & 4.2/3.7 & 10/8 & 10/8 & 50 & 2.8 & 7.9 & 184.1 \\
  HKUST-1 & 4, 8 & 6/4 & 12/8 & 12/8 & 80 & 5.6--10.3 & 0.5--0.6 & 38.6--44.5 \\
  MOF-5 & 4, 8 & 6/4 & 12/8 & 12/8 & 80 & 5.3--10.1 & 0.6 & 41.0--46.0 \\
  ZIF-8 & 4, 8 & 6/3 & 12/8 & 12/8 & 80 & 6.7--12.4 & 0.5--0.6 & 39.3--43.1 \\
  Pd-Cu-Ni-P & 32, 64, 128 & 6/4 & 8/8 & 8/8 & 50 & 8.6--20.4 & 6.0--6.1 & 107.0--107.8 \\
  $\beta$-Ga$_2$O$_3$ & 4, 8, 16 & 8/4 & 8/8 & 6/6 & 50 & 6.7--20.9 & 0.3 & 26.3--29.0 \\
  $\kappa$-Ga$_2$O$_3$ & 4, 8, 16 & 8/4 & 8/8 & 6/6 & 50 & 5.8--19.0 & 0.3 & 25.4--27.5 \\
  PbTe & 4 & 8/4 & 4/4 & 12/12 & 30 & 0.9 & 0.8 & 40.8 \\
  Si & 4, 8, 16 & 5/5 & 8/8 & 6/6 & 50 & 3.6--9.5 & 0.6 & 26.6--27.0 \\
  MoSe$_2$/WSe$_2$ & 4 & 5/5 & 8/8 & 12/8 & 50 & 1.3 & 0.2 & 19.1 \\
  LiH & 4, 8 & 5/5 & 8/8 & 6/6 & 30 & 7.2--12.4 & 0.1 & 8.0--8.3 \\
  Liquid water & 4, 8 & 6/4 & 9/7 & 12/8 & 60 & 11.4--19.6 & 4.4--4.7 & 139.0--143.6 \\
  Cu-C & 4, 8, 16 & 6/4 & 8/8 & 12/12 & 50 & 8.1--25.0 & 17.2--27.7 & 252.2--266.7 \\
    \bottomrule
  \end{tabular*}
\end{table}
\FloatBarrier

\subsection{Training qNEP Models on the SCAN Water Dataset}
\label{sec:qnep_results}

To extend the benchmarks to potentials with explicit electrostatics, we train all three qNEP modes described in \Cref{sec:qnep_framework} on the published SCAN water dataset \cite{Fan2026qNEP, Fan2026qNEPData}.
The dataset contains 1,388 training and 500 validation configurations, of which 164 and 30, respectively, have BEC labels.
The three modes share the same local model, with radial and angular cutoffs of 6 and 4~\AA, maximum descriptor orders of 4 and basis expansion orders of 8 for both channels, and 30 hidden neurons per element.
The angular descriptors include three-body terms up to \(\ell_{\max}^{\mathrm{3b}}=4\) and the four-body invariant \(q_{222}\).
We use a batch size of 8 and the two-stage schedule of \Cref{sec:water_results}, with 400 planned epochs per stage, the same energy and force loss weights, and an AdamW weight decay of \(3\times10^{-3}\).
Following a sweep of the virial and BEC loss weights, we use the same weights across all three modes.
The virial weight increases from 0.01 in the first stage to 0.05 in the second, and the total-charge and BEC weights remain fixed at 0.1 and 0.05, respectively.
\begin{table}[!htbp]
 \centering
 \small
\caption{Fitting accuracy and training times for SCAN water.
Energy, force, virial, and stress RMSEs are evaluated on the 500 validation configurations.
For the WPT models, BEC RMSEs are computed over all 194 labeled configurations across the training and validation sets.
The SNES results are taken from Ref.~\cite{Fan2026qNEP}.
WPT training times are measured on a single RTX 5090.}
 \label{tab:qnep_scan}
 \begin{tabular*}{\linewidth}{@{\extracolsep{\fill}}lrrrrrrr@{}}
 \toprule
 Model & Energy & Force & Virial & Stress & BEC (H) & BEC (O) & Time \\
 & (\energyunit) & (\forceunit) & (\energyunit) & (MPa) & (\(10^{-3}\,e\)) & (\(10^{-3}\,e\)) & (min) \\
 \midrule
  SNES NEP & 1.1 & 81.1 & 7.2 & 219.1 & --- & --- & --- \\
  SNES qNEP1 & 0.9 & 72.8 & 6.4 & 179.2 & 42.0 & 61.0 & --- \\
  SNES qNEP2 & 0.8 & 70.3 & 6.3 & 204.5 & 39.0 & 60.0 & --- \\
  WPT qNEP1 & 1.1 & 72.9 & 4.9 & 149.5 & 44.8 & 66.4 & 27.9 \\
  WPT qNEP2 & 0.9 & 62.3 & 3.7 & 110.6 & 36.3 & 57.2 & 27.1 \\
  WPT qNEP3 & 0.9 & 66.6 & 3.9 & 119.2 & 44.2 & 62.1 & 27.0 \\
 \bottomrule
 \end{tabular*}
\end{table}

All three modes train in 27.0--27.9~min on a single RTX 5090 (\Cref{tab:qnep_scan}).
Among the WPT fits, qNEP2 gives the lowest validation RMSEs for forces, virials, and stresses.
Compared with the published SNES qNEP2 fit, WPT qNEP2 reduces the force RMSE from 70.3 to 62.3~\forceunit{} and the stress RMSE from 204.5 to 110.6~MPa.
The energy RMSE increases slightly, from 0.8 to 0.9~\energyunit.
Across all 194 BEC-labeled configurations, WPT qNEP2 gives the lowest BEC RMSEs among the three WPT fits, with values of \(36.3\times10^{-3}\,e\) for H and \(57.2\times10^{-3}\,e\) for O. The corresponding published SNES qNEP2 values are \(39.0\times10^{-3}\,e\) and \(60.0\times10^{-3}\,e\), respectively.

\FloatBarrier

\subsection{Single-GPU Training on the Original NEP89 Dataset}
\label{sec:nep89_results}

The preceding benchmarks fit separate potentials to individual systems.
We now use WPT to train a single universal potential on the publicly released NEP89 dataset, which contains 537,641 configurations and approximately 18 million atoms \cite{Liang2026NEP89Data}.
We use the same model architecture and descriptor hyperparameters as the original NEP89 model \cite{Liang2026NEP89}.
On a single RTX 5090, we train for 100 epochs in two stages of 50 epochs each, using batch sizes of 64, 128, 256, 512, 1024, and 2048.
Both stages use a weight-decay coefficient of \(3\times10^{-3}\).

\begin{table}[!htbp]
  \centering
  \small
  \caption{Training times on a single RTX 5090 and training-set RMSEs for the best checkpoints of the 100-epoch runs on the original NEP89 dataset. The last row gives the NEP89 reference RMSEs \cite{Liang2026NEP89}.}
  \label{tab:nep89_batch}
  \begin{tabular*}{\linewidth}{@{\extracolsep{\fill}}lrrrr@{}}
    \toprule
    Batch size & Time (min) & Energy (\energyunit) & Force  (\forceunit) & Virial (\energyunit) \\
    \midrule
  64 & 181.7 & 59.0 & 406.7 & 108.9 \\
  128 & 102.4 & 51.7 & 385.3 & 98.9 \\
  256 & 60.1 & 48.5 & 375.9 & 94.8 \\
  512 & 37.6 & 48.4 & 375.1 & 95.4 \\
  1024 & 29.4 & 52.0 & 386.0 & 100.7 \\
  2048 & 29.4 & 62.3 & 416.7 & 116.7 \\
    \midrule
    NEP89 reference & --- & 58.1 & 401.6 & 100.4 \\
    \bottomrule
  \end{tabular*}
\end{table}
\FloatBarrier

As shown in \Cref{tab:nep89_batch} and \Cref{fig:architecture}(b), the runs at batch sizes of 512, 1024, and 2048 complete training within one hour.
Of these three runs, the batch-512 run takes 37.6~min and yields the lowest energy, force, and virial RMSEs. Its best checkpoint, NEP89-B512, is marked by a red star in \Cref{fig:architecture}(b--e).
The RMSEs are 48.4~\energyunit, 375.1~\forceunit, and 95.4~\energyunit, respectively, all below the corresponding NEP89 reference values.
Increasing the batch size from 256 to 512 reduces the training time from 60.1 to 37.6~min with little change in fitting accuracy.

\section{Development and Benchmarking of NEP89-WPT}
\label{sec:expanded_nep89}

\subsection{Dataset Expansion and Model Training}

Although the original NEP89 model defines 89 element types, its publicly released training dataset contains no Ne or Ar atoms.
Following the descriptor-space sampling strategy used for NEP89 \cite{Liang2026NEP89}, we select 74,485 configurations from OMat24 \cite{BarrosLuque2026OMat24} to add Ne and Ar and improve the representation of sparsely sampled chemical environments.
The expanded training set contains approximately 0.6M configurations and covers 89 elements.
It retains the heterogeneous reference methods of NEP89, including inorganic calculations with the Perdew-Burke-Ernzerhof (PBE) functional \cite{Perdew1996PBE} and D3 dispersion with Becke-Johnson (BJ) damping \cite{Grimme2010D3,Grimme2011D3BJ}, \(\omega\)B97M-D3(BJ) for SPICE \cite{Najibi2018D3Functionals,Eastman2023SPICE}, BLYP-D3(0) for ANI-1xnr \cite{Becke1988B88,Lee1988LYP,Zhang2024ANI1xnr}, and MB-pol for water \cite{Medders2014MBpol,Liang2026NEP89}.
The reference labels therefore include van der Waals contributions where these are part of the underlying method.
NEP89-WPT uses radial and angular cutoffs of 6 and 5~\AA, respectively.
We set both maximum descriptor orders to eight and include the four additional four-body invariants \(q_{112}\), \(q_{123}\), \(q_{233}\), and \(q_{134}\).
We then use the two-stage WPT workflow described in \Cref{sec:nep89_results} to train NEP89-WPT in a longer run.

\begin{figure}[!htbp]
 \centering
 \includegraphics[width=\linewidth]{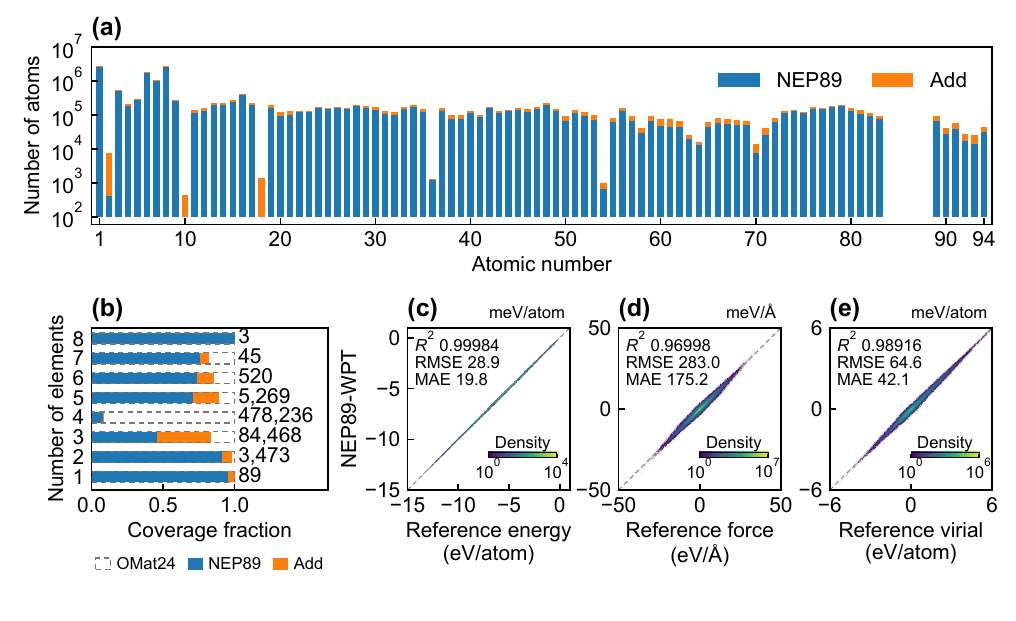}
 \caption{Coverage and training-set parity for the NEP89 dataset expansion.
 (a) Atom counts by element in the original and expanded training sets, ordered by atomic number.
 (b) Fraction of OMat24 chemical systems covered by the original NEP89 and final expanded training sets, grouped by the number of elements per system.
Blue indicates original coverage and orange indicates the gain from expansion.
Dashed outlines and adjacent counts indicate the total number of OMat24 systems in each group.
 (c--e) NEP89-WPT predictions versus reference energies, force components, and virial components for the expanded training set.
 The reported statistics include all eligible entries, including those outside the displayed ranges.}
 \label{fig:nep89_coverage}
\end{figure}

As shown in \Cref{fig:nep89_coverage}(a), the added configurations increase the representation of several elements that were sparsely sampled in the original training set and extend its elemental coverage from 87 to 89.
\Cref{fig:nep89_coverage}(b) shows how the added configurations broaden coverage of the chemical systems represented in OMat24.
The parity plots in \Cref{fig:nep89_coverage}(c--e) give energy, force, and virial RMSEs of 28.9~\energyunit, 283.0~\forceunit, and
64.6~\energyunit, respectively, for NEP89-WPT on the expanded training set.

\subsection{Performance on Matbench Discovery}

\begin{figure}[!htbp]
 \centering
 \includegraphics[width=\linewidth]{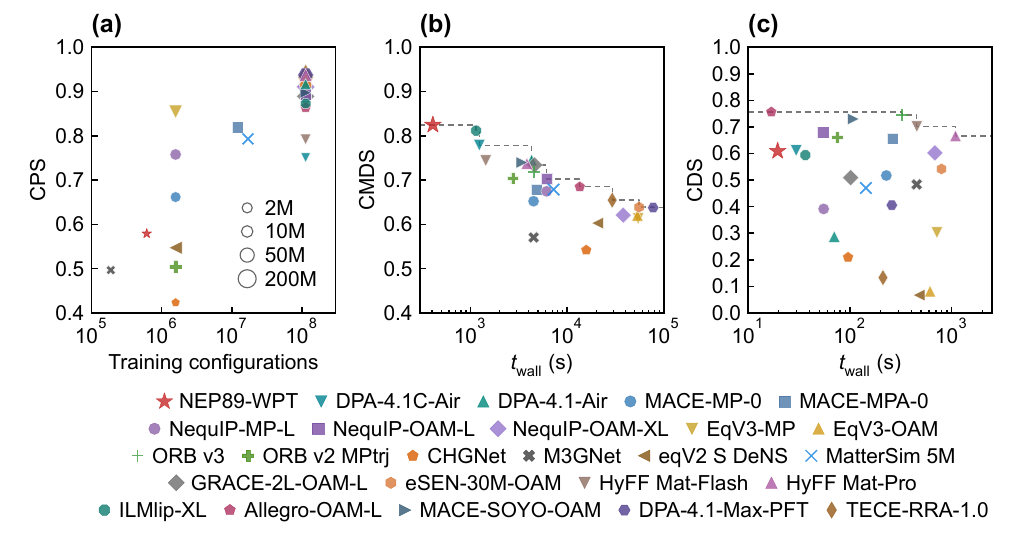}
 \caption{NEP89-WPT on Matbench Discovery.
 (a) Combined performance score (CPS) versus reported training-set size, with marker size indicating parameter count.
 (b) Combined molecular dynamics score (CMDS) versus rollout wall time.
 (c) Combined diatomics score (CDS) versus wall time for the diatomics task.
 The dashed steps trace successive score records in order of decreasing wall time.
 \Cref{tab:matbench_hardware} lists the hardware used for the MD benchmark.}
 \label{fig:matbench}
\end{figure}

To assess how well this fit transfers to materials discovery and simulation tasks, we evaluate NEP89-WPT on Matbench Discovery \cite{Riebesell2025Matbench, MatbenchPinned}.
The combined performance score (CPS) summarizes crystal-stability classification, geometry relaxation, and lattice thermal conductivity \cite{Pota2026ThermalConductivity}.
The combined molecular dynamics score (CMDS) assesses trajectory fidelity and runtime, and the combined diatomics score (CDS) assesses diatomic energy and force curves and runtime.
NEP89-WPT predictions include dispersion contributions.
To compare with the PBE-based reference energies for crystal stability on the Wang-Botti-Marques (WBM) dataset \cite{Wang2021WBM}, we subtract the D3(BJ) dispersion term evaluated with PBE parameters from the predicted energies.
We then fit element-wise energy offsets by ordinary least squares against the Materials Project reference energies (release 2022.10.28) \cite{Jain2013MaterialsProject}.
The dispersion correction uses a pair cutoff of 12~\AA{} and a coordination-number cutoff of 6~\AA.
For the MD benchmark, we use Wisevolve Potential Engine (WPE) \cite{Bu2026WPE} on a single RTX 5090 with the same D3(BJ) subtraction. The benchmark uses eight systems from the Dyna-Mat reference trajectories \cite{Gawkowski2026DynaMat}, with a rollout duration of 20~ps per system.
NEP89-WPT has approximately 1.9 million parameters and achieves a CPS of 0.579 (\Cref{fig:matbench}(a)).
Among the models in \Cref{fig:matbench}(b), NEP89-WPT has the highest CMDS (0.825) and the shortest reported rollout wall time (6.8~min).
It achieves a CDS of 0.609 and completes the diatomics benchmark on a central processing unit (CPU) in 19.5~s, as shown in \Cref{fig:matbench}(c).

\begin{table}[!htbp]
 \centering
 \small
 \caption{Hardware and model references for the MD benchmark
 in \Cref{fig:matbench}(b). Hardware for comparison models is
 taken from the Matbench Discovery records.}
 \label{tab:matbench_hardware}
 \begin{tabular*}{\linewidth}{@{\extracolsep{\fill}}p{0.25\linewidth}p{0.72\linewidth}@{}}
 \toprule
 Hardware & Model \\
 \midrule
 A100-SXM4-40GB &
 DPA-4.1-Air, DPA-4.1-Max-PFT~\cite{Li2026DPA4};
 DPA-4.1C-Air~\cite{Li2026DPA4C};
 NequIP-MP-L, NequIP-OAM-L, NequIP-OAM-XL,
 Allegro-OAM-L~\cite{Tan2025NequIP};
 eSEN-30M-OAM~\cite{Fu2025eSEN};
 eqV2 S DeNS~\cite{BarrosLuque2026OMat24};
 MatterSim 5M~\cite{Yang2024MatterSim};
 HyFF Mat-Pro, HyFF Mat-Flash~\cite{Wang2026HyFF};
 ILMlip-XL~\cite{Hanseroth2026ILMlip};
 MACE-SOYO-OAM~\cite{Liang2026MACESOYO};
 TECE-RRA-1.0~\cite{Xu2026TECE} \\
 A100-SXM4-80GB &
 EqV3-MP, EqV3-OAM~\cite{Liao2026EquiformerV3} \\
 A100-PCIE-40GB &
 GRACE-2L-OAM-L~\cite{Lysogorskiy2025GRACE};
 M3GNet~\cite{Chen2022M3GNet} \\
 AMD Instinct MI300A &
 MACE-MP-0, MACE-MPA-0~\cite{Batatia2025MACE};
 ORB v3~\cite{Rhodes2025OrbV3};
 ORB v2 MPtrj~\cite{Neumann2024Orb};
 CHGNet~\cite{Deng2023CHGNet} \\
 RTX 5090 & NEP89-WPT \\
 \bottomrule
 \end{tabular*}
\end{table}

\FloatBarrier

\section{Molecular Dynamics Simulations of Liquid Water}
\label{sec:md}
\label{sec:water_md}

To complement the Matbench Discovery evaluation, we use liquid water to assess the stability and structural accuracy of MD simulations with WPT-trained potentials.
We first examine NEP89-B512, trained on the original NEP89 dataset in \Cref{sec:nep89_results}, and then compare the water-specific NEP-WPT from \Cref{sec:water_results} with NEP89-WPT from \Cref{sec:expanded_nep89}.

\begin{figure}[!htb]
 \centering
 \includegraphics[width=\linewidth]{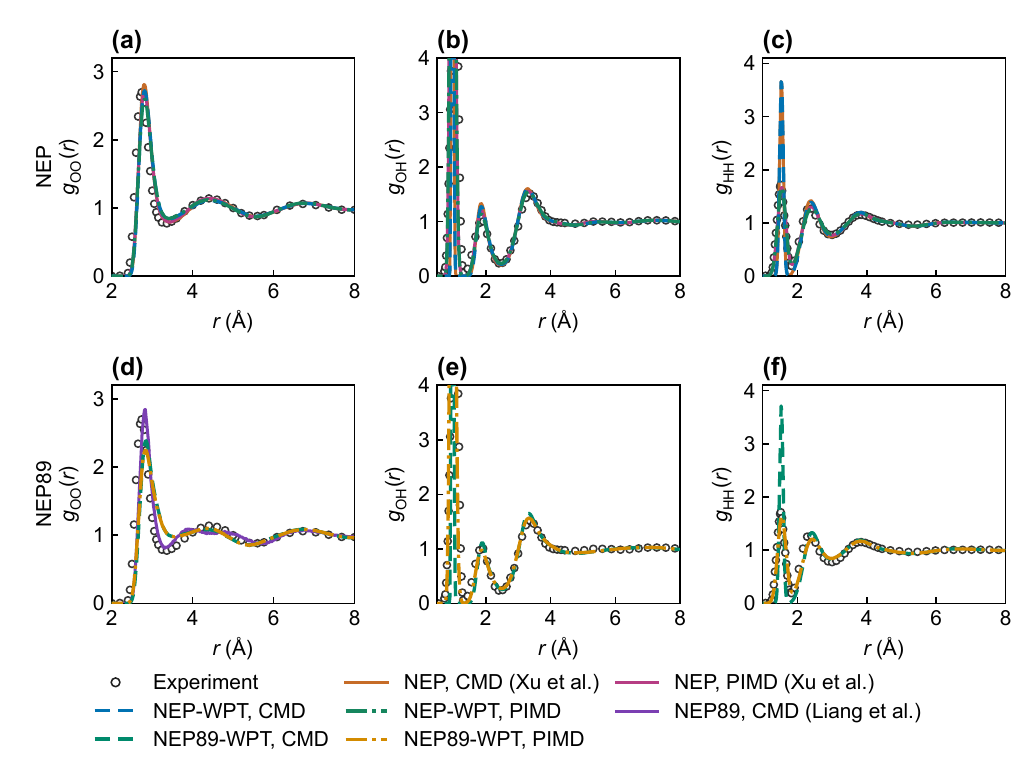}
 \caption{Liquid-water RDFs for the water-specific NEP-WPT model (top) and NEP89-WPT (bottom), with experimental and published simulation data.
 The columns show O-O, O-H, and H-H correlations.
 The present CMD and 32-bead PIMD runs use 300~K and 24,576 atoms.
 Experimental data are from Ref.~\cite{Soper2000Water}.
 The simulation references are from Ref.~\cite{Xu2025Water} for NEP-MB-pol and Ref.~\cite{Liang2026NEP89} for the O-O correlation of NEP89.
 The intramolecular O-H peak extends beyond the displayed range.}
 \label{fig:water_rdf}
\end{figure}

We perform CMD and PIMD in GPUMD \cite{Xu2025GPUMD4} with WPE \cite{Bu2026WPE} as the potential-evaluation backend.
All simulations start from the same 24,576-atom liquid-water configuration from Ref.~\cite{Xu2025Water}, with a mass density of approximately 1.003~g/cm\textsuperscript{3}.
The target temperature is 300~K.
For CMD, we use the canonical (NVT) ensemble with the Bussi-Donadio-Parrinello thermostat \cite{Bussi2007VelocityRescaling}.
For PIMD, we use the path-integral integrator with 32 beads per atom \cite{Ying2025PIMD}.
Both methods use an integration time step of 0.5~fs and a thermostat relaxation time of 100~fs.
The equilibration and production stages last 200~ps each for CMD and 10 and 20~ps, respectively, for PIMD.
During production, we sample the O-O, O-H, and H-H RDFs every 100 steps using 400 radial bins up to 8~\AA.
We compare the resulting RDFs with experimental data at 298~K and 1~bar \cite{Soper2000Water}.

As shown in \Cref{fig:architecture}(f), the CMD and PIMD runs for NEP89-B512 take 8.0 and 15.2~min, respectively, on the same RTX 5090 used for training.
The resulting RDFs reproduce the main features of the experimental curves, as shown in \Cref{fig:architecture}(g--i).
\Cref{fig:water_rdf} compares the corresponding results for NEP-WPT and NEP89-WPT, with the largest differences appearing at short separations.
In \Cref{fig:water_rdf}(a, d), the first O-O peak is closer to the experimental height for the water-specific MB-pol fit than for NEP89-WPT.
The peak is lower in the PIMD trajectories than in the corresponding CMD trajectories for both potentials, decreasing from 2.7 to 2.6 for the MB-pol fit and from 2.3 to 2.2 for NEP89-WPT.
For both potentials, the peak maximum remains in the same radial bin.
All three potentials yield stable trajectories throughout the 400 ps CMD and 30 ps PIMD simulations.

\FloatBarrier
\section{Summary and Conclusions}
\label{sec:discussion}
\label{sec:conclusion}

We have presented WPT, CUDA-native software for training NEP and all three qNEP modes using analytical mini-batch gradients and on-GPU parameter updates.
Using WPT on a single RTX 5090, we trained an NEP on the original NEP89 dataset in 37.6~min, achieving lower training-set errors in energy, forces, and virials than the corresponding NEP89 reference values.
On the same GPU, the 44 selected NEP fits across 19 datasets each took less than an hour, and the three qNEP fits to SCAN water with BEC labels each took less than 30 min.
We expanded the elemental and chemical coverage of the NEP89 dataset to train NEP89-WPT.
With WPE as the potential-evaluation backend, NEP89-WPT achieved the highest CMDS (0.825) and the shortest reported rollout wall time (6.8~min) in the Matbench Discovery trajectory comparison.
In CMD and PIMD simulations of liquid water, WPT-trained potentials also reproduced the main features of the experimental RDFs.

\section*{Declaration of Competing Interest}

Zheyong Fan is the founder of Wisevolve, and Hekai Bu is affiliated with Wisevolve.
Wisevolve develops WPT and WPE, both of which are used in this study.
These relationships are disclosed as potential competing interests.

\section*{Software and Data Availability}
The original training datasets are available from the sources cited in this work. 
The additional configurations used to train NEP89-WPT were drawn from the publicly available OMat24 dataset. 
The WPT binary, the NEP89-WPT potential file, and the
corresponding Matbench Discovery prediction files  are freely available at \url{https://github.com/Wisevolve/Wisevolve-Potential-Trainer}.

\bibliography{refs}
\end{document}